# Probing Local Density Response of Quantum Hall Bulk and Edge States with Microwave Microscopy

Hongtao Yan[1,*], Shangyi S. Guo[1,*], Anzhuoer Li[1,*], Liangjun Qi[1], Kaile Wang[1], Shaopeng Feng[1], Xinglu Que[1], Sirapas Tangton[1], Rui Chen[1], Shizai Chu[1], Kenji Watanabe[2], Takashi Taniguchi[3], Allan H. MacDonald[1,†], J.I.A. Li[1,‡], Keji Lai[1,§]

[1] Department of Physics, The University of Texas at Austin, Austin, Texas 78712, USA

[2] Research Center for Electronic and Optical Materials, National Institute for Materials Science, 1-1 Namiki, Tsukuba 305-0044, Japan

[3] Research Center for Materials Nanoarchitectonics, National Institute for Materials Science, 1-1 Namiki, Tsukuba 305-0044, Japan

[*] These authors contributed equally to this work.

[†] Contact author: macdpc@physics.utexas.edu

[‡] Contact author: jia.li@austin.utexas.edu

[§] Contact author: kejilai@physics.utexas.edu

## Abstract

Microwave impedance microscopy (MIM) is widely used to image topological and correlated phases of matter, yet what it actually measures in these quantum states has remained unsettled. Here we address this question by a combined experimental, theoretical, and numerical study of gated monolayer graphene devices in the quantum Hall (QH) regime. We show that MIM probes the two-particle density response function through tip-sample Coulomb coupling. In the bulk, the density response acts as a series network of resistors and capacitors set by the longitudinal conductivity and quantum capacitance, respectively, allowing MIM to extract the chemical potential and thermodynamic gaps of QH states. In the fully incompressible $\nu = 2$ state, MIM detects a finite sheet polarizability from virtual mixing of Landau levels, with a magnitude consistent with the quantum metric value. At the sample boundary, we identify two distinct types of MIM edge peaks. For the dissipationless QH edge, the peak width is set by the tip-sample geometry rather than by edge magnetoplasmons. Away from integer filling, the Hall current piles charge against the boundary and produces a broader, dissipative peak. Our results establish MIM as a quantitative local probe of electrodynamics, thermodynamics, and quantum geometry in quantum materials.

# I. Introduction

Electromagnetic excitation at gigahertz (GHz) frequencies ($f$) offers a unique window into the low-energy charge dynamics of quantum materials, with photon energies well below typical single-particle gaps. In this regime, the microwave response bridges the thermodynamic and dynamical properties of electronic systems through its sensitivity to compressibility, relaxation, and collective excitations. Microwave spectroscopy has therefore long been used to study quantum Hall (QH) systems [1–4], superconductors [5], and magnetic materials [6]. Near-field microwave microscopy [7,8] further extends these capabilities with spatial resolution far below the centimeter-scale free-space wavelength. Establishing a synergistic relationship between microwave imaging and microscopic quantum theory is essential for identifying correlated and topological states and informing future quantum technologies.

As one such implementation, microwave impedance microscopy (MIM) [8,9] measures the nanoscale tip-sample admittance $Y_{\mathrm{ts}}$ by confining the GHz field near the apex of a sharp probe. Because of the capacitive coupling, MIM provides noninvasive access to buried structures and is particularly suited to probing fragile quantum states at low temperatures ($T$) and high magnetic fields ($B$). The technique has thus rapidly emerged as a powerful probe of quantum materials [10–18]. However, MIM signatures of these quantum states have mostly been interpreted through phenomenological, conductivity-based lumped element models that have rarely been tested quantitatively. Benchmarking MIM against microscopic quantum theory is therefore indispensable for validating its sensitivity to intrinsic electronic properties and guiding its application to more complex quantum systems. In this context, monolayer graphene in the QH regime provides a controlled testbed through its well-established Landau level physics [19–21]. Tuning the filling factor ($\nu$) gives access to both compressible and incompressible bulk states, as well as topologically nontrivial chiral edge states with gapless excitations.

In this work, we use monolayer graphene in the QH regime to establish what MIM measures and what it can reveal. Combining millikelvin MIM with theoretical analysis and numerical simulations, we show that the MIM signal is governed by the local density-density response function, which leads to four main findings. First, in the bulk, the density response can be approximated by a series network of resistors and capacitors (RC) set by the longitudinal conductivity and quantum capacitance, respectively, allowing MIM to extract the chemical potential and thermodynamic gaps of integer and fractional QH states. Second, incompressible QH insulators, which are inert in both transport and compressibility measurements, remain polarizable. MIM detects the virtual mixing of Landau levels by the tip field, with a magnitude at $\nu = 2$ that agrees with the quantum metric value of the filled Landau level. Third, the sharp edge peak at $\nu = 2$ arises from a compressible and dissipationless edge channel, whose apparent width is set by the tip-sample geometry rather than by edge magnetoplasmons. Fourth, away from integer filling, the Hall current piles charge against the boundary and produces a broad, dissipative peak near the edge. Our work establishes the foundation for MIM to study the energetics and charge dynamics of emergent quantum phenomena.

# II. MIM response in the bulk

The tip-sample configuration in our dilution-refrigerator-based MIM [22] with tuning-fork feedback [23] is illustrated in Fig. 1(a). Three back-gated monolayer graphene devices have been studied with consistent results [Supplemental Material (SM) [24], Sec. S1]. Figure 1(b) shows the bulk MIM signals, which are proportional to the imaginary (MIM-Im) and real (MIM-Re) parts of $Y_{\mathrm{ts}}$, taken at $B$ = 8 T, $T$ = 160 mK, and $f$ = 2.86 GHz. Owing to improvements in our experimental setup, the signal-to-noise ratio is much higher than that in our previous report [17], and weak fractional states at $\nu = \pm 1/3$ and $\pm 2/3$ are now clearly resolved [26,27]. The improved data quality allows us to quantitatively examine the conventional lumped element model of MIM, in which the graphene layer is fully characterized by its 2D conductivity tensor $\boldsymbol{\sigma}$. For a uniform graphene bulk, the Hall current flows azimuthally and accumulates no charge, leaving the longitudinal conductivity $\sigma_{xx}$ as the only component in the equivalent circuit in Fig. 1(c). Under this assumption, the imaginary and real parts of $Y_{\mathrm{ts}}$ can be computed as a function of $\sigma_{xx}$ using finite element analysis (FEA). The resulting response curves [Fig. 1(d)] appear throughout the MIM literature [8,9] and have been confirmed in samples where quantum effects are not prominent [28,29]. Evidently, if $\sigma_{xx}$ were the only relevant parameter, all measured data would fall onto one single curve in the scatter plot of MIM-Re against MIM-Im, as shown in Fig. 1(e). In contrast, the experimental data in Fig. 1(e) clearly deviate from the dome-like trajectory. This striking discrepancy indicates that the conductivity tensor alone cannot account for the MIM bulk response in the QH regime.

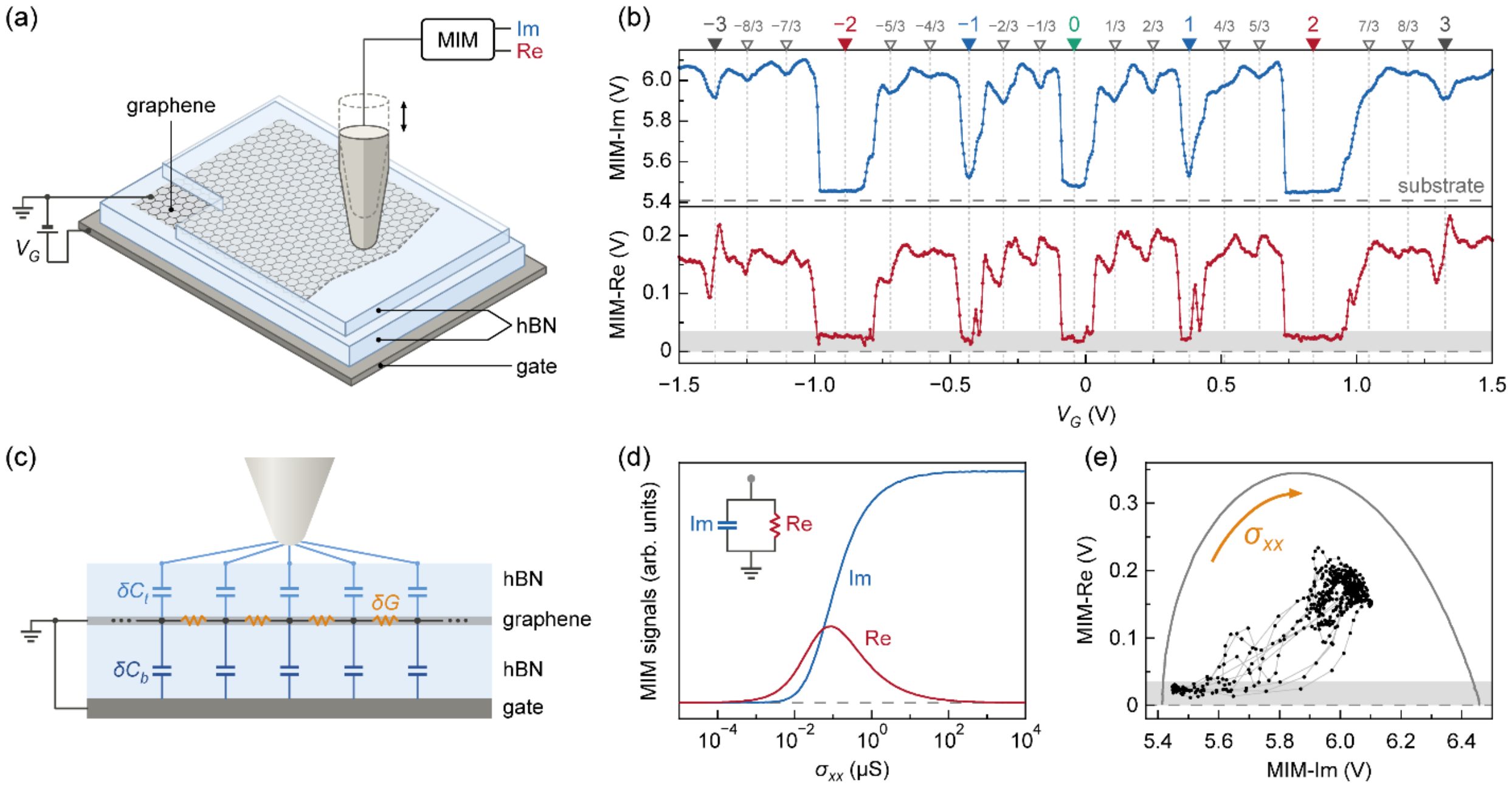

**FIG. 1. Bulk MIM response beyond the conductivity-only model. (a)** Schematic of the experimental setup. The monolayer graphene encapsulated in hexagonal boron nitride (hBN) with a few-layer graphite gate is probed by a tapping mode MIM tip. The dashed line represents the natural graphene boundary. **(b)** Bulk MIM-Im (top) and MIM-Re (bottom) versus gate voltage $V_G$ at $B$ = 8 T, $T$ = 160 mK, and $f$ = 2.86 GHz. The dashed line and gray band mark the MIM-Im substrate level and MIM-Re noise floor, respectively. **(c)** Equivalent circuit of the conventional conductivity-only model, in which graphene is described by microscopic conductors set by $\sigma_{xx}$. **(d)** Simulated MIM-Im and MIM-Re versus $\sigma_{xx}$ for the model in (c). **(e)** MIM-Re versus MIM-Im for the data in (b) (black dots) and for the simulation in (d) (solid line).

The failure of the conductivity-only model motivates us to revisit the MIM contrast mechanism. As illustrated in Fig. 2(a), a tip at position $\mathbf{r}_t$ driven at voltage $V_t$ carries a complex charge $Q_t(t) \propto e^{i\omega t}$ with $\omega = 2\pi f$ , which produces an external potential $V_{\text{ext}}(\mathbf{r}, t) = Q_t(t)G(\mathbf{r}_t, \mathbf{r})$ at position $\mathbf{r}$ in the sample, with $G$ being the electrostatic Green’s function. This potential induces an electron number density change $\delta n(\mathbf{r}', t) = -e \int d\mathbf{r}\, \chi(\mathbf{r}', \mathbf{r}; \omega)V_{\text{ext}}(\mathbf{r}, t)$ at position $\mathbf{r}'$ in the sample, where $\chi(\mathbf{r}, \mathbf{r}'; \omega)$ is the dynamical density-density response function. The induced charge in turn generates a potential at the tip, $V_{\text{ts}} = -e \int d\mathbf{r}'\, G(\mathbf{r}', \mathbf{r}_t)\delta n(\mathbf{r}', t)$. Because the tip voltage is fixed by the external source, a compensating current $I_{\text{ts}} = -i\omega C_t V_{\text{ts}}$ must flow to the tip, where $C_t$ is the tip-to-ground capacitance. Combining these steps, we obtain $Y_{\text{ts}} = I_{\text{ts}}/V_t$ as

$$Y_{\text{ts}} = -i\omega e^2 C_t^2 \int d\mathbf{r}\, d\mathbf{r}'\, G(\mathbf{r}_t, \mathbf{r})\chi(\mathbf{r}, \mathbf{r}'; \omega)G(\mathbf{r}', \mathbf{r}_t). \tag{1}$$

As the starting point of our analysis, Eq. (1) clarifies the underlying physics of near-field microwave imaging. Just as scanning tunneling microscopy (STM) [30] probes the single-particle spectral function through quantum tunneling, MIM probes the two-particle density response function through quasi-electrostatic coupling. Although Eq. (1) was previously derived in Ref. [31], our analysis goes considerably further by explicitly calculating $\chi$ for both the bulk and edge states in the QH regime.

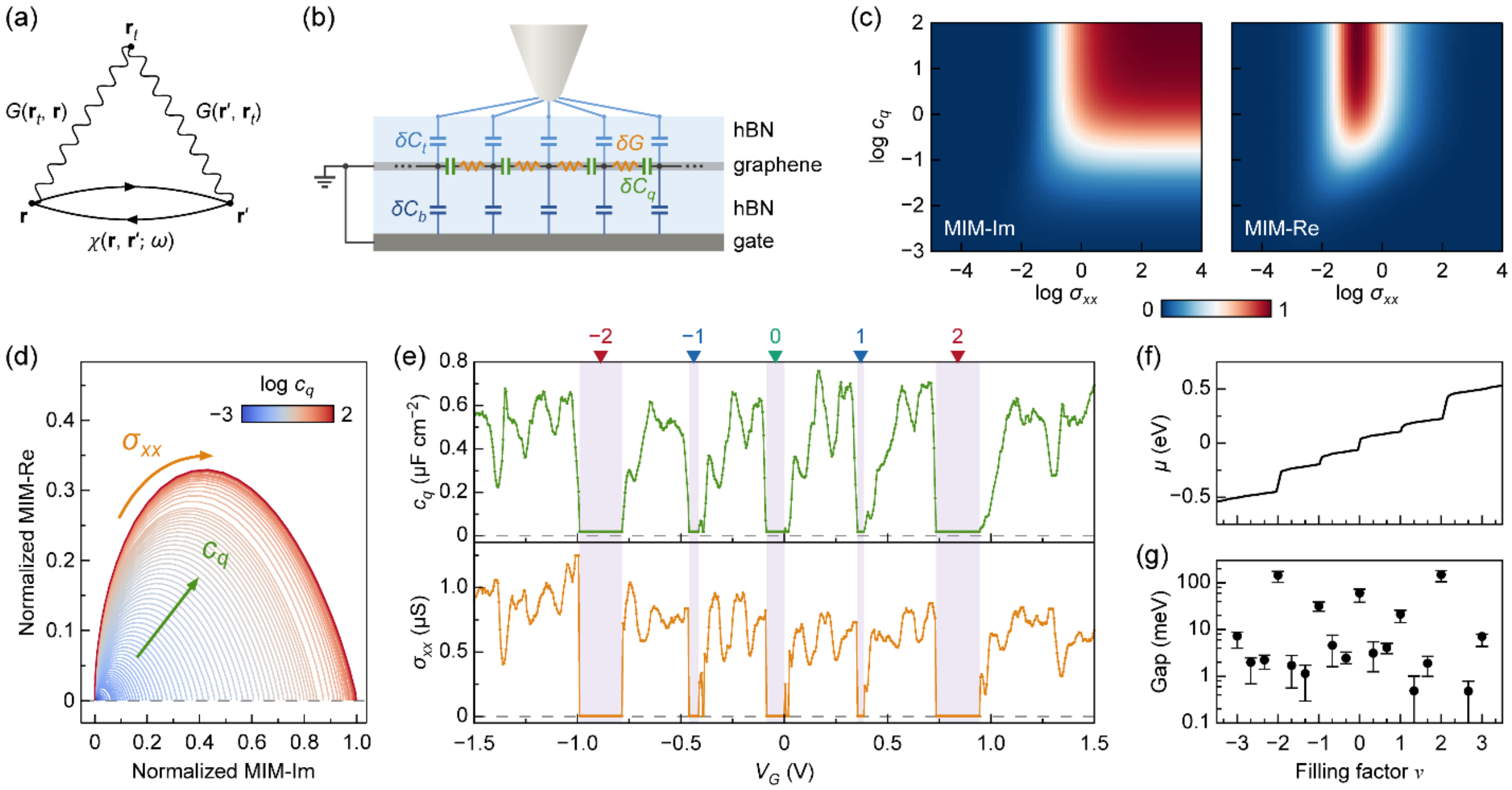

**FIG. 2. Density response analysis of the MIM bulk response.** **(a)** One-loop diagram of the density response theory. The tip at $\mathbf{r}_t$ couples to the sample through the electrostatic Green’s function $G$ (wavy lines). The sample responds through the density-density response function $\chi$ (bubble with arrows). **(b)** Equivalent circuit of the graphene bulk, where the conductors set by $\sigma_{xx}$ are in series with capacitors set by $c_q$. **(c)** Simulated MIM-Im (left) and MIM-Re (right) maps versus $\sigma_{xx}$ and $c_q$, each normalized to its full range. In this figure, $\sigma_{xx}$ and $c_q$ are expressed in units of $\mu\text{S}$ and $\mu\text{F}\,\text{cm}^{-2}$, respectively. **(d)** Simulated MIM-Re versus MIM-Im trajectories with $\sigma_{xx}$ swept at fixed $c_q$. The dome shrinks toward the origin as $c_q$ decreases. **(e)** $c_q$ (top) and $\sigma_{xx}$ (bottom) versus $V_G$ extracted from the data in Fig. 1(b). The shaded segments correspond to regions where MIM-Re is at the noise floor and data conversion is inaccurate. **(f)** Chemical potential $\mu$ versus $\nu$ obtained from $c_q$ and the bottom gate capacitance $c_b$. **(g)** Thermodynamic gaps extracted from jumps in $\mu$ at integer and fractional QH states. Error bars reflect uncertainties in gap extraction (SM, Sec. S4).

In the bulk of graphene, where 2D translational symmetry holds, $Y_{\mathrm{ts}}$ can be expressed in momentum space as an integral over the in-plane wavevector $\mathbf{q}$,

$$Y_{\mathrm{ts}} = -i\omega e^2 C_t^2 \int \frac{d^2\mathbf{q}}{(2\pi)^2} G(\mathbf{q})\chi(\mathbf{q},\omega)G(-\mathbf{q}). \tag{2}$$

In a thermally equilibrated bulk with diffusive charge transport, the inverse response function can be expanded to leading order in frequency (SM, Sec. S2), $\chi^{-1}(\mathbf{q},\omega) \approx \chi^{-1}(\mathbf{q},0) - ie^2\omega/(q^2\sigma_{xx})$. In the static limit, $\chi$ in a uniform bulk approaches the negative of the electronic compressibility, i.e., $\chi(\mathbf{q} \to \mathbf{0},0) \approx -\,\partial n/\partial\mu$. Defining $c_q = e^2\,\partial n/\partial\mu$ as the quantum capacitance [32] per unit area, with $\mu$ being the chemical potential, we approximate the response function as

$$\chi(\mathbf{q},\omega) \approx -\frac{1}{ie^2\omega}\left[(i\omega c_q)^{-1} + (q^2\sigma_{xx})^{-1}\right]^{-1}. \tag{3}$$

Equation (3) is the central result of our analysis of the MIM bulk response, which encompasses two types of sample response. The first is a shift of the local chemical potential, which is governed by the thermodynamic density of states and is possible only if states are available near the Fermi level to accommodate the charge. The second is a redistribution of the local charge density driven by the electrodynamic motion of carriers, which can be described by Ohmic transport within the Drude model. In contrast to conventional MIM analysis [Fig. 1(c)], Eq. (3) indicates that the graphene layer should be modeled as a series RC network of microscopic capacitors set by $c_q$ and conductors set by $\sigma_{xx}$, as illustrated in Fig. 2(b).

To capture the local charging effect in Eq. (3), we extend the conductivity-only FEA model to include the quantum capacitance within a classical drift-diffusion framework (SM, Sec. S3). Here the drift and diffusion current densities in graphene can be expressed as $\mathbf{J}_{\mathrm{dr}} = -\sigma_{xx}\nabla_{\parallel}V$ and $\mathbf{J}_{\mathrm{diff}} = eD(\partial n/\partial\mu)\nabla_{\parallel}\delta\mu$, respectively, where $V$ is the quasistatic potential, $D$ is the diffusion constant, and $\delta\mu$ is the induced change in chemical potential. Using the generalized Einstein relation $\sigma_{xx} = e^2D(\partial n/\partial\mu)$, the total charge current density can be written compactly as $\mathbf{J} = \mathbf{J}_{\mathrm{dr}} + \mathbf{J}_{\mathrm{diff}} = -\sigma_{xx}\nabla_{\parallel}U$, where $U \equiv V - \delta\mu/e$ is the electrochemical potential in voltage units. Given that the induced sheet charge density is $\rho_{\mathrm{2D}} = -e\delta n = c_q(U - V)$, the continuity equation $\nabla_{\parallel} \cdot \mathbf{J} + i\omega\rho_{\mathrm{2D}} = 0$ in graphene becomes $\nabla_{\parallel} \cdot (\sigma_{xx}\nabla_{\parallel}U) - i\omega c_q(U - V) = 0$. In the FEA, this partial differential equation in the graphene sheet and the quasistatic field equations in the surrounding dielectrics are solved self-consistently for $U$ and $V$. As detailed in Sec. S3 of the SM, the equivalent circuit of graphene in the numerical simulation is again a series RC network, establishing a rigorous connection to Eq. (3).

With two independent variables $c_q$ and $\sigma_{xx}$ in the simulation, the MIM response curves in Fig. 1(d) become two response maps in Fig. 2(c). For a fixed $c_q$, varying $\sigma_{xx}$ again traces a dome-like trajectory in the scatter plot [Fig. 2(d)]. As $c_q$ decreases from infinity, the dome shrinks and moves toward the bottom left corner. Extracting $c_q$ and $\sigma_{xx}$ from these maps nevertheless requires care as the response weakens. We therefore first exclude regions where MIM-Re lies within the noise floor, which coincide with the highly incompressible $\nu = 0, \pm 1$, and $\pm 2$ states. Away from these regions, the MIM data can be inverted to obtain $c_q$ and $\sigma_{xx}$ [Fig. 2(e)]. The quantitative determination of $c_q$ also provides access to thermodynamic properties that are traditionally studied by capacitance measurements [33–35]. While $c_q$ cannot be accurately determined in the shaded regions in Fig. 2(e), its value there is much smaller than $c_b$, the geometric capacitance per unit area of the bottom gate. As a result, we can still evaluate the chemical potential $\mu \propto \int [c_b/(c_b + c_q)] dV_G$, with $c_q \ll c_b$ at the strong QH states (SM, Sec. S4), as plotted in Fig. 2(f). The jumps in $\mu$ at integer and fractional QH states correspond to their thermodynamic gaps, as shown in Fig. 2(g). The extracted energy gaps at $B$ = 8 T are consistent with literature values [36,37], supporting the validity of our model. Finally, in Sec. S5 of the SM, we show that the MIM-Re spikes next to the $\nu = 0, \pm 1$ plateaus may be associated with negative compressibility due to exchange interactions [33,37] or collective motion of charged spin textures [38,39]. Further studies are needed to understand the nature of these features.

Returning to the data at $\nu = 0, \pm 1, \pm 2$, we note that MIM-Im stays above the substrate level [upper left inset of Fig. 3(a)] while MIM-Re drops to the noise floor. Phenomenologically, this suggests that these incompressible states are polarizable with an effective in-plane permittivity $\varepsilon_{\parallel}$, which can be extracted from FEA (SM, Sec. S6). The solid line in Fig. 3(a) shows the simulated MIM-Im (scaled to the metallic limit) as a function of $\alpha_{\mathrm{2D}}/\varepsilon_0 = [(\varepsilon_{\parallel} - \varepsilon_{\mathrm{hBN},\parallel})/\varepsilon_0]\, t_g$, where $\alpha_{\mathrm{2D}}$ is the sheet polarizability [40,41], $\varepsilon_0$ is the vacuum permittivity, $\varepsilon_{\mathrm{hBN},\parallel} = 6.9\varepsilon_0$ is the in-plane permittivity of hBN, and $t_g$ is the graphene thickness used in the FEA. The MIM-Im contrast over the substrate can then be converted to $\alpha_{\mathrm{2D}}$. As illustrated in the lower right inset of Fig. 3(a), the parallel capacitor set by $\varepsilon_{\parallel}$ leads to a dielectric response even when the conductor set by $\sigma_{xx}$ is open-circuited. In other words, the approximation of $\chi(\mathbf{q}, \omega)$ in Eq. (3), which retains the density of states and diffusive conductivity, is inadequate when $\sigma_{xx}$ vanishes. Instead, one needs to expand the static response function of an insulator to second order in $q$ as $\chi(\mathbf{q}, 0) \approx -\partial n/\partial \mu - (\alpha_{\mathrm{2D}}/e^2)q^2$, which remains finite when $c_q \to 0$. For the $\nu = 2$ state, $\alpha_{\mathrm{2D}}$ can be evaluated from the analytical $\chi$ function [42] by retaining the dominant $0 \to 1$ transition (SM, Sec. S6),

$$\chi^{\mathrm{bulk}}(\mathbf{q}, \omega) \approx \frac{q^2}{2\pi} e^{-q^2 l_B^2/2} \left( \frac{1}{-\hbar\omega - \hbar\omega_B + i\eta} - \frac{1}{-\hbar\omega + \hbar\omega_B + i\eta} \right), \tag{4}$$

where $l_B = \sqrt{\hbar/(eB)}$ is the magnetic length, $\hbar\omega_B$ is the bulk gap, and $\eta$ is the level broadening. Since $\hbar\omega_B$ is much greater than $\hbar\omega$ and $\eta$, Eq. (4) reduces to $\chi^{\mathrm{bulk}}/q^2 \approx -1/(\pi\hbar\omega_B)$ in the limit of $q \to 0$. Using the independently measured $\hbar\omega_B \approx$ 150 meV at $\nu = 2$ in Fig. 2(g), we obtain $\alpha_{\mathrm{2D}}/\varepsilon_0 \approx e^2/(\pi\varepsilon_0\hbar\omega_B) =$ 39 nm, which is in good agreement with the experimental data in Fig. 3(a). Before our work, the dielectric response of graphene in the QH regime [43] and the out-of-plane layer polarizability of bilayer graphene [44] were studied only by global capacitance measurements. To our knowledge, this is the first spatially resolved quantitative measurement of the in-plane polarizability of an incompressible QH state.

The sheet polarizability $\alpha_{\mathrm{2D}}$ is connected to quantum geometry through virtual electronic transitions [45,46]. The detection of $\alpha_{\mathrm{2D}}$ by MIM is illustrated in Fig. 3(b), where the in-plane tip field virtually mixes the empty $N = 1$ Landau level with the occupied $N = 0$ level, shifting the electron density so that the induced dipole oscillates in phase with the microwave field [Fig. 3(c)].

For the isotropic QH bulk with dispersionless Landau levels considered here, a single virtual transition with energy gap $\Delta$ gives the simple relation $\alpha_{\mathrm{2D}} = e^2 g/\Delta$, where $g$ is the integrated trace of the quantum metric (SM, Sec. S6). Moreover, the full metric obeys $g \geq |C|/(2\pi)$, where $C$ is the ground state Chern number, giving $g \geq 1/\pi$ at $\nu = \pm 2$ [47–49]. For the dominant $0 \rightarrow 1$ transition with $\Delta = \hbar\omega_B$, the lower bound yields $\alpha_{\mathrm{2D}} = e^2/(\pi\hbar\omega_B)$, the same expression as obtained from Eq. (4). In short, MIM provides a local measurement of the intrinsic polarizability of insulators, which, together with information about the relevant excitation energies, constrains the integrated quantum metric of topological bands. Finally, in the single-particle picture, the $\nu = 0$ and $\pm 1$ states involve the same virtual inter-Landau-level transitions as $\nu = \pm 2$, and would thus have the same polarizability. Instead, the data in Fig. 3(a) indicate that these broken-symmetry states within the $N = 0$ manifold are much more polarizable. The enhanced polarizability therefore points to additional low-energy channels associated with the interaction-driven order, such as collective modes of the QH ferromagnet.

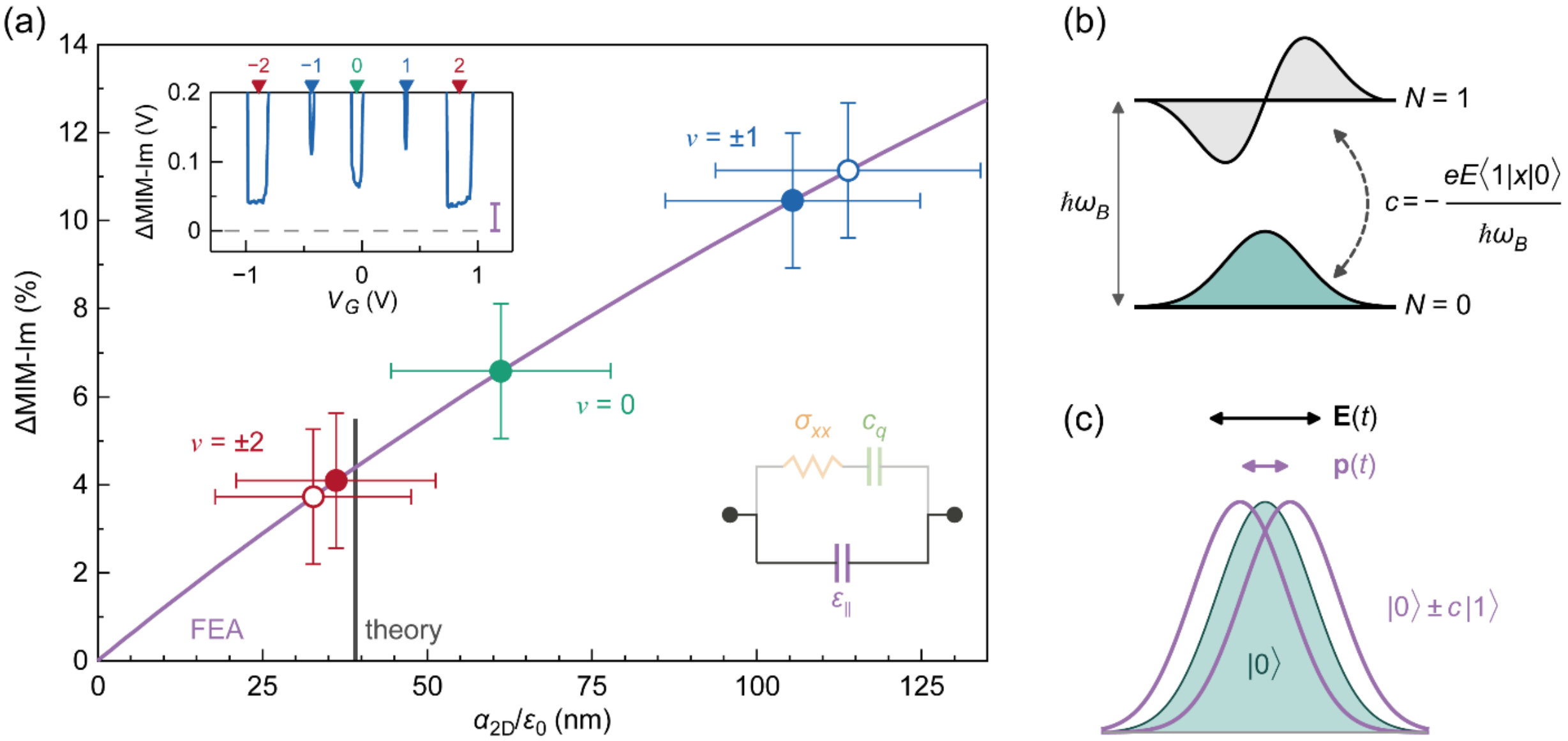

**FIG. 3. Polarizability of incompressible QH states. (a)** MIM-Im contrast relative to the substrate, scaled to the metallic limit, i.e., the lower right corner in Fig. 2(d), versus $\alpha_{\mathrm{2D}}/\varepsilon_0$. The solid purple line is determined by FEA. Circles correspond to MIM-Im data at $\nu = 0, \pm 1, \pm 2$ from Fig. 1(b). Filled and open circles denote $\nu \leq 0$ and $\nu > 0$, respectively. Error bars reflect the noise in the measured MIM-Im signal. The gray line marks the theoretical value calculated from Eq. (4). Upper left inset: enlarged view of the MIM-Im data from Fig. 1(b), showing the signal (determined by the purple bar) above the substrate level. Lower right inset: equivalent circuit in which the finite MIM response arises from the polarization branch when $\sigma_{xx} = 0$. **(b)** Virtual mixing of occupied $N = 0$ and empty $N = 1$ Landau level states by the in-plane electric field $E$ at $\nu = 2$, with mixing amplitude $c$ and Landau level gap $\hbar\omega_B$. **(c)** Reversible polarization during a microwave cycle. Teal and purple curves illustrate the unperturbed and field-mixed states, respectively. The induced dipole $\mathbf{p}(t)$ follows the oscillating field $\mathbf{E}(t)$.

## III. MIM response at the edge

We now move on to discuss the gate-dependent MIM data across the natural boundary of graphene [Fig. 4(a)]. Representative line profiles are displayed in Fig. 4(b) for clarity. Consistent with our previous work [17], the $\nu = 0$ state is fully gapped with no peak at the edge, whereas the $\nu = 1$ and $2$ states develop sharp edge peaks ($\approx 100$ nm wide) in the MIM-Im channel. Furthermore, a broad ($\approx 300$ nm wide) peak-like feature appears in MIM-Im far from integer fillings, where no dissipationless edge strips are expected. Its evolution with filling factor is asymmetric about half filling. As $\nu$ decreases from a half-integer toward the adjacent integer state, the feature splits into two branches, one merging into the bulk and the other sharpening into the QH edge or vanishing at $\nu = 0$. In contrast, as $\nu$ increases from a half-integer toward the next integer, the peak simply narrows into the QH edge or vanishes at $\nu = 0$.

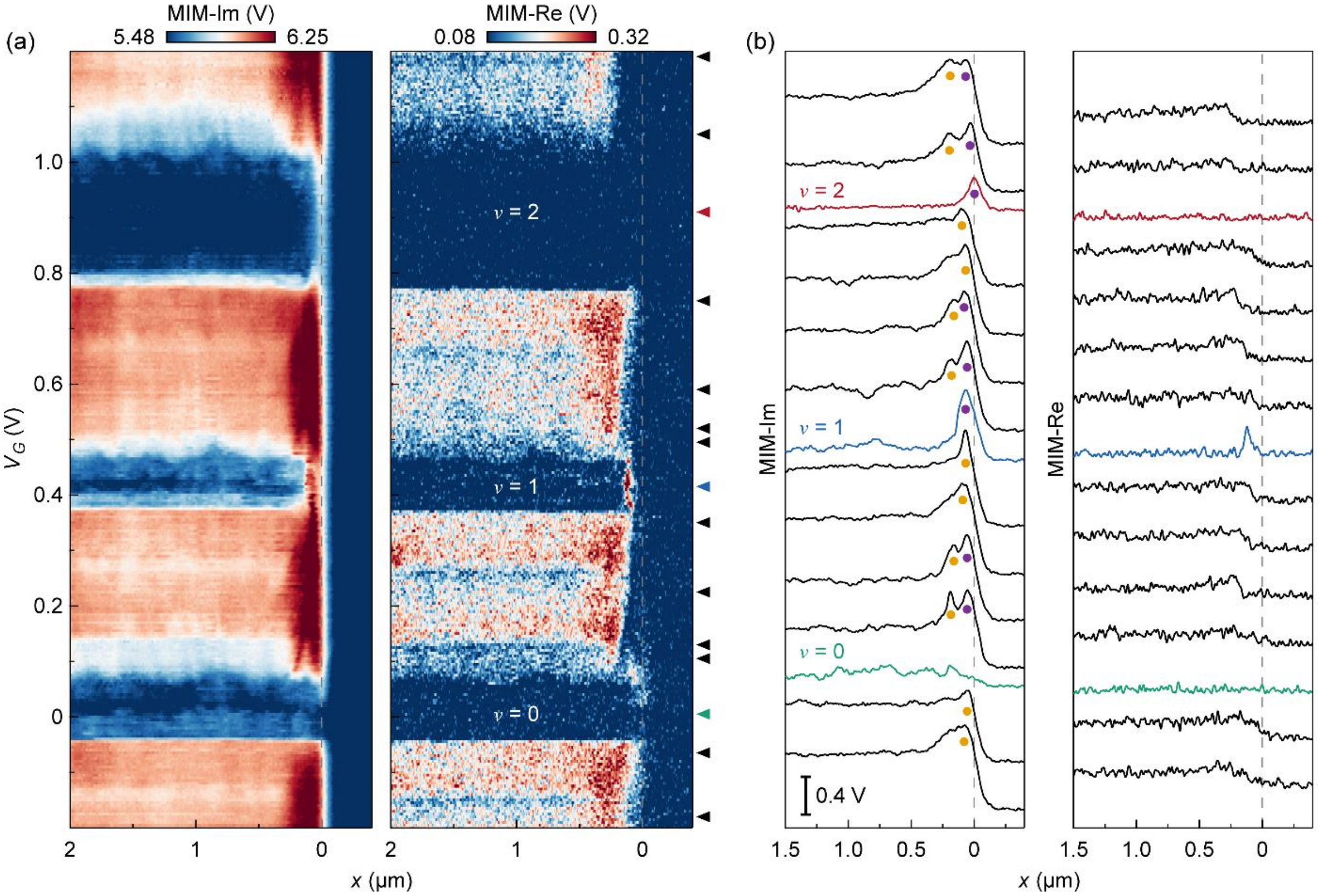

**FIG. 4. Gate-dependent microwave response across the graphene edge. (a)** MIM-Im (left) and MIM-Re (right) maps versus $V_G$ and position $x$ across the natural graphene edge at $B$ = 8 T, $T$ = 160 mK, and $f$ = 2.86 GHz. Dashed lines mark the graphene edge at $x$ = 0, with graphene occupying $x$ > 0. The $\nu = 0$, 1, and 2 states are labeled in the MIM-Re map. Triangles mark the gate voltages used for the profiles in (b). **(b)** Corresponding MIM-Im (left) and MIM-Re (right) line profiles, vertically offset for clarity. Green, blue, and red curves highlight $\nu = 0$, 1, and 2, respectively. Yellow markers track the broad MIM-Im maxima and the inner branch. Purple markers track the outer maxima near the edge. The 0.4 V scale bar applies to both channels.

The sharp MIM-Im edge peak of the $\nu = 2$ state deserves closer examination. Figure 5(a) shows the edge profiles taken at $B$ = 8 T for frequencies ranging from 0.41 to 4.91 GHz. Remarkably, all MIM-Im traces collapse onto a single curve, exhibiting a pronounced peak with a full width at half maximum (FWHM) of 90 nm. In Fig. 5(b), we also show the $\nu = 2$ edge profiles ($f$ = 2.86 GHz) as $B$ varies from 4 T to 8 T. The height and width of the edge peak decrease only slightly with increasing $B$. Note also that the MIM-Im signal over the graphene bulk is clearly higher than that over the substrate in both Figs. 5(a) and 5(b), which is a direct view in real space of the bulk polarizability discussed above. Moreover, the bulk polarizability extracted from the $\nu = 2$ profiles at $B$ = 3.5–8 T increases with decreasing $B$, in agreement with $\alpha_{2\mathrm{D}} = e^2/(\pi\hbar\omega_B) \propto B^{-1/2}$ (SM, Sec. S6). The insensitivity of the edge peak to $f$ and its weak dependence on $B$ place a key constraint on any model of the MIM edge response.

MIM has been widely used to spatially resolve topological edge states [10–17]. In Sec. S7 of the SM, we summarize the apparent edge widths of QH, quantum spin Hall, and quantum anomalous Hall states in the literature. The reported values, mostly between 0.2 and 2 μm, are significantly larger than the intrinsic edge width, which in the QH case is set by $l_B$ ($\approx 9$ nm at 8 T), as demonstrated by STM studies [50,51]. To account for this discrepancy, a recent work [31] attributes the MIM edge peaks to collective edge magnetoplasmon (EMP) excitations [3,4,52], whose wavelength can reach several microns in realistic samples. In our experiment, although the apparent width of 90 nm is still much larger than $l_B$, it can be fully accounted for by the broadening due to the tip apex (80 nm in diameter) and tip-sample distance (20 nm top hBN and 3.5 nm oscillation amplitude). There is thus no need to invoke EMP modes to explain our data.

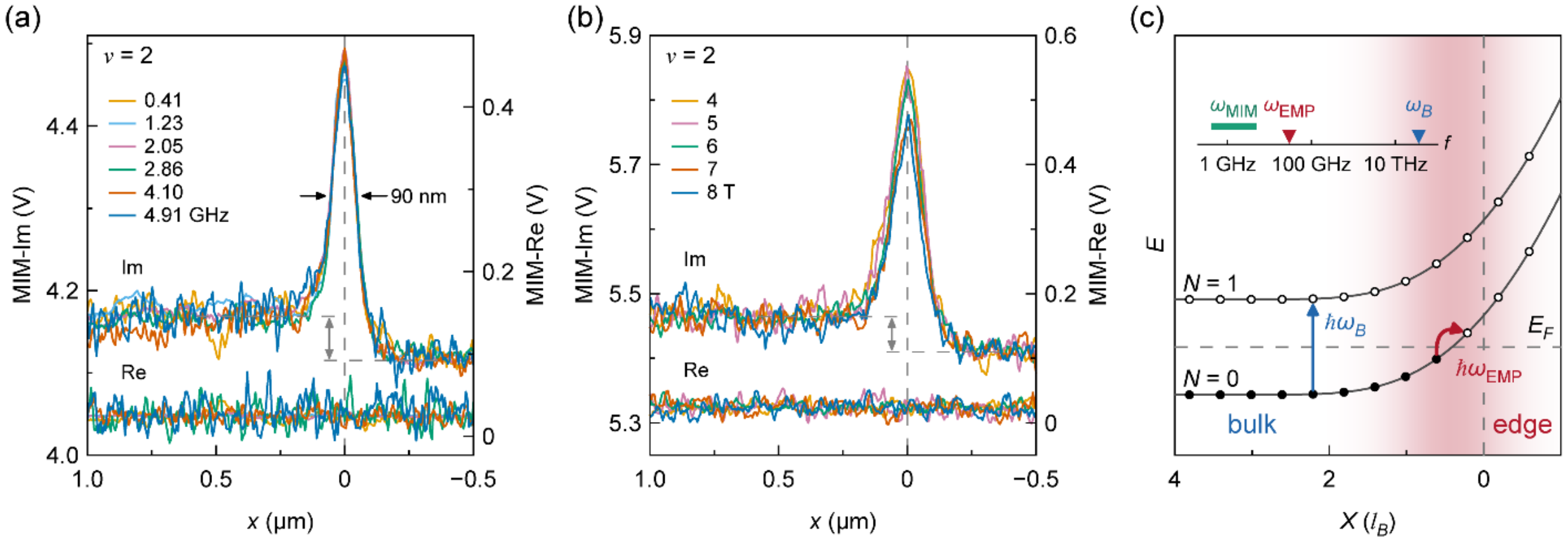

**FIG. 5. MIM edge response of the $\nu = 2$ state.** **(a)** MIM-Im and MIM-Re profiles at $B$ = 8 T for $f$ = 0.41–4.91 GHz. Arrows mark the approximately 90 nm FWHM of the MIM-Im peak. **(b)** MIM-Im and MIM-Re profiles at $f$ = 2.86 GHz for $B$ = 4–8 T. Both data sets were acquired at $T$ = 160 mK and normalized to the substrate level. Vertical dashed lines mark the graphene edge at $x = 0$ with graphene occupying $x > 0$. Gray double arrows indicate the contrast between bulk and substrate MIM-Im signals. Tapping amplitudes are approximately 3.5 and 10 nm in (a) and (b), respectively. **(c)** Distinct bulk and edge excitation energy scales underlying the QH edge response. Blue and red arrows indicate the bulk gap $\hbar\omega_B$ and the much smaller EMP energy $\hbar\omega_{\mathrm{EMP}}$, respectively. The $N = 0$ and 1 Landau levels are shown schematically versus guiding center position $X$. Filled and open circles denote occupied and empty states. Dashed lines mark the Fermi level $E_F$ and the edge at $X = 0$. Red shading highlights the edge region. Inset: frequency scales of the MIM excitation, the estimated EMP mode, and the bulk gap.

When applying the density response theory to the edge, we note that for the boundary at $x = 0$ with graphene occupying $x > 0$, translational symmetry holds only along $y$. Both $\chi$ and $G$ in Eq. (1) can therefore be Fourier transformed only along $y$ while retaining $x$ and $x'$. In addition, the direct Hartree-type Coulomb interaction must be included within the random phase approximation (RPA) when calculating the response function $\chi_{\mathrm{RPA}}$. As detailed in Sec. S8 of the SM, the MIM edge response is given by

$$Y_{\mathrm{ts}} = -i\omega e^2 C_t^2 \int \frac{dq_y}{2\pi} \int dx\, dx'\, G(x_t, x; q_y) \chi_{\mathrm{RPA}}(x, x'; q_y, \omega) G(x', x_t; -q_y), \tag{5}$$

where $x_t$ is the tip coordinate normal to the edge and $q_y$ is the wavevector along the edge. Equation (5) relates the MIM edge profile to the spatial structure of $\chi_{\mathrm{RPA}}$ and the probe geometry described by $G$. At integer QH states, the intrinsic spread of $Y_{\mathrm{ts}}$ is determined by the spatial extent of $\chi_{\mathrm{RPA}}$. In Sec. S8 of the SM, we show that the orbital vertices in $\chi_{\mathrm{RPA}}$ contain a Gaussian factor that peaks at the graphene edge with a width comparable to $l_B$, which produces the intrinsic MIM edge profile. On the other hand, the apparent edge width is broadened by the geometric factors in $G$, including the tip size and tip-sample distance. The measured $\nu = 2$ edge width and its insensitivity to $\omega$ in Fig. 5(a) are thus naturally explained by the theory.

To evaluate the magnitude of $Y_{\mathrm{ts}}$ at the QH edge, we take the narrow-edge limit in which $l_B$ is much smaller than the tip diameter and tip-graphene separation. In this limit, the transverse $(x, x')$ dependence of the wavefunctions drops out, and the remaining momentum sum reduces to the Lindhard function of a single edge branch, as described by chiral Luttinger liquid theory [53,54] (SM, Sec. S8). The resulting response function for the positive-frequency branch at a positive integer filling $\nu$ can be approximated as

$$\chi_{\mathrm{RPA}}^{\mathrm{edge}}(q_y, \omega) \approx \frac{\nu q_y e^{-q_y^2 l_B^2/2}}{2\pi[\hbar\omega - \hbar\omega_{\mathrm{EMP}}(q_y) - i\eta]}. \tag{6}$$

Here the EMP frequency [31,52] is given by $\hbar\omega_{\mathrm{EMP}} \approx \hbar|v_d|q_y + [\nu e^2 q_y/(4\pi^2\varepsilon)] \ln[1/(q_y l_B)]$, where $v_d$ is the single-particle drift velocity at the Fermi crossing and $\varepsilon$ is the absolute permittivity of the surrounding dielectric medium. We emphasize that $\omega_{\mathrm{EMP}}$ simply denotes the pole of $\chi_{\mathrm{RPA}}$ when $\eta \to 0$, and Eq. (6) does not imply the excitation of resonant EMP modes by MIM. Using the sample perimeter $L \approx 100$ μm, the unscreened model gives a first EMP frequency of approximately 30 GHz at $\nu = 2$ and $q_y = 2\pi/L$ (SM, Sec. S8), well above the frequencies in Fig. 5(a). A comparison between Eqs. (4) and (6) indicates that $\chi_{\mathrm{RPA}}^{\mathrm{edge}} \propto \omega_{\mathrm{EMP}}^{-1}$ within a narrow strip of width $l_B$ at the edge, whereas $\chi^{\mathrm{bulk}} \propto \omega_B^{-1}$. As illustrated in Fig. 5(c), the ability of MIM to resolve topological boundaries therefore originates from the large separation between the edge and bulk energy scales, $\hbar\omega_{\mathrm{EMP}} \ll \hbar\omega_B$. In addition, since $B$ enters $\omega_{\mathrm{EMP}}$ through $l_B$ in the logarithm, the height of the $\nu = 2$ edge peak depends only weakly on the magnetic field, consistent with the observation in Fig. 5(b). Finally, Eq. (6) suggests that as $\omega$ approaches $\omega_{\mathrm{EMP}}$, MIM-Re would exhibit an absorptive peak and the resonant contribution to MIM-Im would change sign across the resonance (SM, Sec. S8). Future experiments with tunable $\omega$ and/or $\omega_{\mathrm{EMP}}$ are needed to access such collective edge dynamics.

The theoretical analysis above allows us to build numerical models of the graphene edge. In accordance with Eq. (6) and Fig. 5(c), we model the $\nu = 2$ edge strip as a compressible channel of width 10 nm [55,56] with large $c_q$ and $\sigma_{xx}$, as illustrated in Fig. 6(a). The bulk, on the other hand, has a vanishing $\sigma_{xx}$, a quantized Hall conductivity $\sigma_{xy}$, a small $c_q$, and a finite sheet polarizability $\alpha_{\mathrm{2D}}$. In the 3D FEA, the charging contribution to the MIM response $Y_{\mathrm{ts}} \propto I_{\mathrm{ts}} \propto i\omega \int d\mathbf{r}\, G(\mathbf{r}_t, \mathbf{r}) \rho_{\mathrm{2D}}(\mathbf{r})$ can be understood intuitively from the distribution of the induced sheet charge density $\rho_{2\mathrm{D}}$ in the graphene plane. Figures 6(b) and 6(c) show the reactive and dissipative components, i.e., the real and imaginary parts, of $\rho_{2\mathrm{D}}$ for two representative tip positions, where the reactive charge appears only in the edge strip and the dissipative charge is negligible. Correspondingly, the simulated $Y_{\mathrm{ts}}$ profiles in Fig. 6(d) display an edge peak in MIM-Im with a FWHM of $\approx 100$ nm and zero signal in MIM-Re, in good agreement with the data in Fig. 5. Details of FEA can be found in Sec. S9 of the SM.

The FEA also elucidates the origin of the broad peak-like feature in Fig. 4 away from the major QH states. At $\nu = 0.5$, for instance, graphene is characterized solely by its bulk $c_q$, $\sigma_{xx}$, and $\sigma_{xy}$, with no chiral strip of width $l_B$ at the edge. As shown in Fig. 6(e), $\sigma_{xy}$ in the bulk only makes the current circulate around the tip without producing charge accumulation. Near the boundary, however, the circulation is truncated such that charge piles up along the edge. Such edge charge accumulation is the same $\sigma_{xy}$-driven boundary effect that underlies the dynamical Hall effect in bounded 2D electron systems [57,58]. Using only these bulk parameters, the FEA yields the spatial distribution of the reactive and dissipative components of $\rho_{2\mathrm{D}}$ [Figs. 6(f) and 6(g), respectively]. The corresponding $Y_{\mathrm{ts}}$ profiles in Fig. 6(h) capture both the broad (FWHM $\approx$ 250 nm) MIM-Im edge peak and the finite MIM-Re observed experimentally. In Sec. S9 of the SM, we show that the characteristic length $\ell$ illustrated in Fig. 6(e) is set by the charging dynamics of the RC network. Moreover, the double-peak feature at $\nu$ slightly above an integer in Fig. 4 emerges naturally when both the compressible edge strip and the bulk parameters are retained. In short, FEA simulations built on the density response theory account quantitatively for most key features of our experiment.

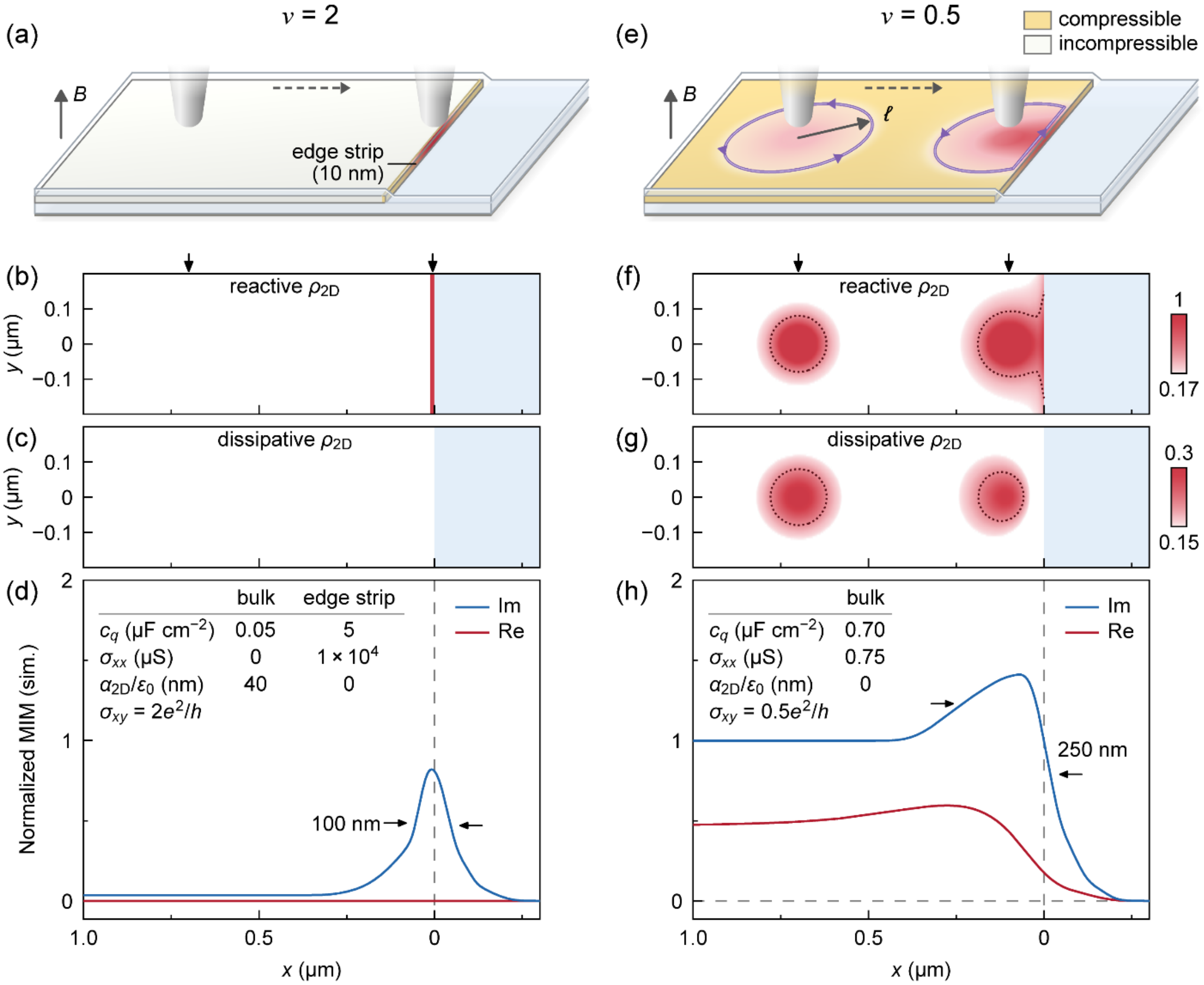

**FIG. 6. Distinct mechanisms of MIM edge peaks at QH states and partial fillings.** FEA results are shown for $\nu = 2$ [(a)–(d)] and $\nu = 0.5$ [(e)–(h)]. **(a), (e)** Schematics of the tip-induced charge (red shading) as the tip moves from the bulk to the edge (dashed arrows). Yellow and white regions are compressible and incompressible, respectively. At $\nu = 2$, the induced charge enters only the compressible edge strip with a width of 10 nm. At $\nu = 0.5$, the charge spreads around the tip over the RC charging length $\ell$. The Hall circulation of the charging current (purple loops), which closes around the tip in the bulk, is truncated at the boundary, where charge accumulates. **(b), (f)** Reactive and **(c), (g)** dissipative components of the induced sheet charge density $\rho_{2\mathrm{D}}$ for the two tip positions marked by arrows, normalized to the color bars. Dotted lines in (f) and (g) indicate contours of constant charge density. Light blue regions are outside the sample. **(d), (h)** Simulated MIM-Im (blue) and MIM-Re (red) profiles with the parameters listed. The outside level is subtracted from each profile, and all profiles are normalized to the bulk MIM-Im response at $\nu = 0.5$. Arrows mark the FWHM of the MIM-Im edge peaks. Vertical dashed lines mark the graphene edge at $x = 0$, with graphene occupying $x > 0$.

# IV. Conclusion

In summary, by combining millikelvin MIM with density response theory and numerical simulation, we have established that near-field microwave imaging measures the local density-density response of a quantum material. In the bulk, MIM probes both the thermodynamic density of states and dissipative transport, yielding local chemical potentials and thermodynamic gaps of integer and fractional QH states. In incompressible insulators, MIM accesses the in-plane sheet polarizability, a quantity tied to the quantum metric that is difficult to access by transport and compressibility measurements. At sample boundaries, MIM distinguishes a dissipationless topological edge channel from a dissipative, Hall-driven charge pileup. These capabilities can be applied directly to moiré and other correlated materials, where fractional Chern insulators, generalized Wigner crystals, and unconventional superconductors call for local probes of both thermodynamics and quantum geometry.

## Acknowledgments

The MIM measurements were primarily supported by the U.S. Department of Energy, Office of Science, Basic Energy Sciences, under Award No. DE-SC0019025. The numerical simulations and data analysis were supported by the Gordon and Betty Moore Foundation, Grant No. GBMF12238 (DOI: 10.37807/gbmf12238). Device fabrication and initial characterization were supported by Air Force Office of Scientific Research under award number FA9550261B218. K.L., J.I.A.L., and A.H.M. acknowledge the support by the National Science Foundation through the Center for Dynamics and Control of Materials, a Materials Research Science and Engineering Center, under Cooperative Agreement No. DMR-2308817. K.W. and T.T. acknowledge support from the CREST (JPMJCR24A5), JST and World Premier International Research Center Initiative (WPI), MEXT, Japan.

H.Y. and K.L. designed the experiments and analyzed the data. H.Y. performed the main MIM measurements. H.Y., L.Q., and K. Wang performed the numerical simulations. A.L. and A.H.M. carried out the theoretical analysis. S.S.G. fabricated the devices and performed their initial characterization. K. Watanabe and T.T. provided the hBN crystals. H.Y. and K.L. wrote the manuscript. All authors discussed the results and contributed to the manuscript.

## Data Availability

The data that support the findings of this article are openly available [59].

## Conflicts of Interest

The authors declare no conflicts of interest.

## AI Use Disclosure

The authors used ChatGPT (OpenAI, GPT-6.1 Sol) to assist in proofreading and stylistic polishing of the manuscript, and Claude (Anthropic, Claude Opus 5.5) to assist in figure layout and manuscript formatting. The authors reviewed and verified all AI-assisted output and take full responsibility for the content of this article.

# References

[1] E. Y. Andrei, G. Deville, D. C. Glattli, F. I. B. Williams, E. Paris, and B. Etienne, Observation of a magnetically induced Wigner solid, Phys. Rev. Lett. **60**, 2765 (1988).

[2] V. I. Talyanskii, A. V. Polisski, D. D. Arnone, M. Pepper, C. G. Smith, D. A. Ritchie, J. E. Frost, and G. A. C. Jones, Spectroscopy of a two-dimensional electron gas in the quantum-Hall-effect regime by use of low-frequency edge magnetoplasmons, Phys. Rev. B **46**, 12427 (1992).

[3] N. Kumada, P. Roulleau, B. Roche, M. Hashisaka, H. Hibino, I. Petković, and D. C. Glattli, Resonant edge magnetoplasmons and their decay in graphene, Phys. Rev. Lett. **113**, 266601 (2014).

[4] A. C. Mahoney, J. I. Colless, L. Peeters, S. J. Pauka, E. J. Fox, X. Kou, L. Pan, K. L. Wang, D. Goldhaber-Gordon, and D. J. Reilly, Zero-field edge plasmons in a magnetic topological insulator, Nat. Commun. **8**, 1836 (2017).

[5] W. N. Hardy, D. A. Bonn, D. C. Morgan, R. Liang, and K. Zhang, Precision measurements of the temperature dependence of $\lambda$ in $YBa_2Cu_3O_{6.95}$: Strong evidence for nodes in the gap function, Phys. Rev. Lett. **70**, 3999 (1993).

[6] C. Kittel, On the theory of ferromagnetic resonance absorption, Phys. Rev. **73**, 155 (1948).

[7] Z. Chu, L. Zheng, and K. Lai, Microwave microscopy and its applications, Annu. Rev. Mater. Res. **50**, 105 (2020).

[8] M. E. Barber, E. Y. Ma, and Z.-X. Shen, Microwave impedance microscopy and its application to quantum materials, Nat. Rev. Phys. **4**, 61 (2022).

[9] K. Lai, W. Kundhikanjana, M. Kelly, and Z.-X. Shen, Modeling and characterization of a cantilever-based near-field scanning microwave impedance microscope, Rev. Sci. Instrum. **79**, 063703 (2008).

[10] K. Lai, W. Kundhikanjana, M. A. Kelly, Z.-X. Shen, J. Shabani, and M. Shayegan, Imaging of Coulomb-driven quantum Hall edge states, Phys. Rev. Lett. **107**, 176809 (2011).

[11] Y.-T. Cui *et al.*, Unconventional correlation between quantum Hall transport quantization and bulk state filling in gated graphene devices, Phys. Rev. Lett. **117**, 186601 (2016).

[12] E. Y. Ma *et al.*, Unexpected edge conduction in mercury telluride quantum wells under broken time-reversal symmetry, Nat. Commun. **6**, 7252 (2015).

[13] Y. Shi *et al.*, Imaging quantum spin Hall edges in monolayer $WTe_2$, Sci. Adv. **5**, eaat8799 (2019).

[14] M. Allen, Y. Cui, E. Y. Ma, M. Mogi, M. Kawamura, I. C. Fulga, D. Goldhaber-Gordon, Y. Tokura, and Z.-X. Shen, Visualization of an axion insulating state at the transition between 2 chiral quantum anomalous Hall states, Proc. Natl. Acad. Sci. U.S.A. **116**, 14511 (2019).

[15] W. Lin *et al.*, Direct visualization of edge state in even-layer $MnBi_2Te_4$ at zero magnetic field, Nat. Commun. **13**, 7714 (2022).

[16] Z. Ji, H. Park, M. E. Barber, C. Hu, K. Watanabe, T. Taniguchi, J.-H. Chu, X. Xu, and Z.-X. Shen, Local probe of bulk and edge states in a fractional Chern insulator, Nature **635**, 578 (2024).

[17] H. Yan, C.-C. Tseng, A. Li, M. Kumar, K. Wang, S. Chu, K. Watanabe, T. Taniguchi, A. H. MacDonald, M. Yankowitz, and K. Lai, Microwave imaging of edge conductivity in graphene at charge neutrality and quantum Hall states, Phys. Rev. Lett. **136**, 176603 (2026).

[18] L. W. Cao, C. Wu, L. Lyu, L. Cohen, N. Samuelson, Z. Yan, S. Pancholi, K. Watanabe, T. Taniguchi, D. E. Parker, A. F. Young, and M. T. Allen, Layer-resolved microwave imaging of a van der Waals heterostructure, Nano Lett. **26**, 6287 (2026).

[19] K. S. Novoselov, A. K. Geim, S. V. Morozov, D. Jiang, M. I. Katsnelson, I. V. Grigorieva, S. V. Dubonos, and A. A. Firsov, Two-dimensional gas of massless Dirac fermions in graphene, Nature **438**, 197 (2005).

[20] Y. Zhang, Y.-W. Tan, H. L. Stormer, and P. Kim, Experimental observation of the quantum Hall effect and Berry’s phase in graphene, Nature **438**, 201 (2005).

[21] M. O. Goerbig, Electronic properties of graphene in a strong magnetic field, Rev. Mod. Phys. **83**, 1193 (2011).

[22] Z. Jiang, S. K. Chong, P. Zhang, P. Deng, S. Chu, S. Jahanbani, K. L. Wang, and K. Lai, Implementing microwave impedance microscopy in a dilution refrigerator, Rev. Sci. Instrum. **94**, 053701 (2023).

[23] Y.-T. Cui, E. Y. Ma, and Z.-X. Shen, Quartz tuning fork based microwave impedance microscopy, Rev. Sci. Instrum. **87**, 063711 (2016).

[24] See Supplemental Material at [URL will be inserted by publisher] for measurements on additional devices, derivations of the density response functions, finite element simulations, and details of parameter extraction. The Supplemental Material includes Ref. [25].

[25] R. Kubo, Statistical-mechanical theory of irreversible processes. I. General theory and simple applications to magnetic and conduction problems, J. Phys. Soc. Jpn. **12**, 570 (1957).

[26] X. Du, I. Skachko, F. Duerr, A. Luican, and E. Y. Andrei, Fractional quantum Hall effect and insulating phase of Dirac electrons in graphene, Nature **462**, 192 (2009).

[27] K. I. Bolotin, F. Ghahari, M. D. Shulman, H. L. Stormer, and P. Kim, Observation of the fractional quantum Hall effect in graphene, Nature **462**, 196 (2009).

[28] D. Wu *et al.*, Uncovering edge states and electrical inhomogeneity in $MoS_2$ field-effect transistors, Proc. Natl. Acad. Sci. U.S.A. **113**, 8583 (2016).

[29] Z. Chu, M. Yang, P. Schulz, D. Wu, X. Ma, E. Seifert, L. Sun, X. Li, K. Zhu, and K. Lai, Impact of grain boundaries on efficiency and stability of organic-inorganic trihalide perovskites, Nat. Commun. **8**, 2230 (2017).

[30] J. Tersoff and D. R. Hamann, Theory of the scanning tunneling microscope, Phys. Rev. B **31**, 805 (1985).

[31] T. Wang, C. Wu, M. Mogi, M. Kawamura, Y. Tokura, Z.-X. Shen, Y.-Z. You, and M. T. Allen, Probing the edge states of Chern insulators using microwave impedance microscopy, Phys. Rev. B **108**, 235432 (2023).

[32] S. Luryi, Quantum capacitance devices, Appl. Phys. Lett. **52**, 501 (1988).

[33] J. P. Eisenstein, L. N. Pfeiffer, and K. W. West, Negative compressibility of interacting two-dimensional electron and quasiparticle gases, Phys. Rev. Lett. **68**, 674 (1992).

[34] L. A. Ponomarenko, R. Yang, R. V. Gorbachev, P. Blake, A. S. Mayorov, K. S. Novoselov, M. I. Katsnelson, and A. K. Geim, Density of states and zero Landau level probed through capacitance of graphene, Phys. Rev. Lett. **105**, 136801 (2010).

[35] G. L. Yu *et al.*, Interaction phenomena in graphene seen through quantum capacitance, Proc. Natl. Acad. Sci. U.S.A. **110**, 3282 (2013).

[36] A. F. Young, C. R. Dean, L. Wang, H. Ren, P. Cadden-Zimansky, K. Watanabe, T. Taniguchi, J. Hone, K. L. Shepard, and P. Kim, Spin and valley quantum Hall ferromagnetism in graphene, Nat. Phys. **8**, 550 (2012).

[37] F. Yang, A. A. Zibrov, R. Bai, T. Taniguchi, K. Watanabe, M. P. Zaletel, and A. F. Young, Experimental determination of the energy per particle in partially filled Landau levels, Phys. Rev. Lett. **126**, 156802 (2021).

[38] H. Zhou, H. Polshyn, T. Taniguchi, K. Watanabe, and A. F. Young, Solids of quantum Hall skyrmions in graphene, Nat. Phys. **16**, 154 (2020).

[39] H. Zhu, G. Sambandamurthy, Y. P. Chen, P. Jiang, L. W. Engel, D. C. Tsui, L. N. Pfeiffer, and K. W. West, Pinning-mode resonance of a Skyrme crystal near Landau-level filling factor $\nu = 1$, Phys. Rev. Lett. **104**, 226801 (2010).

[40] R. Resta and S. Sorella, Electron localization in the insulating state, Phys. Rev. Lett. **82**, 370 (1999).

[41] I. Souza, T. Wilkens, and R. M. Martin, Polarization and localization in insulators: Generating function approach, Phys. Rev. B **62**, 1666 (2000).

[42] K. Shizuya, Electromagnetic response and effective gauge theory of graphene in a magnetic field, Phys. Rev. B **75**, 245417 (2007).

[43] B. Skinner, G. L. Yu, A. V. Kretinin, A. K. Geim, K. S. Novoselov, and B. I. Shklovskii, Effect of dielectric response on the quantum capacitance of graphene in a strong magnetic field, Phys. Rev. B **88**, 155417 (2013).

[44] A. A. Zibrov, C. Kometter, H. Zhou, E. M. Spanton, T. Taniguchi, K. Watanabe, M. P. Zaletel, and A. F. Young, Tunable interacting composite fermion phases in a half-filled bilayer-graphene Landau level, Nature **549**, 360 (2017).

[45] I. Komissarov, T. Holder, and R. Queiroz, The quantum geometric origin of capacitance in insulators, Nat. Commun. **15**, 4621 (2024).

[46] Y. Onishi and L. Fu, Quantum weight: A fundamental property of quantum many-body systems, Phys. Rev. Research **7**, 023158 (2025).

[47] R. Roy, Band geometry of fractional topological insulators, Phys. Rev. B **90**, 165139 (2014).

[48] Y. Onishi and L. Fu, Topological bound on the structure factor, Phys. Rev. Lett. **133**, 206602 (2024).

[49] Y. Onishi and L. Fu, Fundamental bound on topological gap, Phys. Rev. X **14**, 011052 (2024).

[50] A. Coissard, A. G. Grushin, C. Repellin, L. Veyrat, K. Watanabe, T. Taniguchi, F. Gay, H. Courtois, H. Sellier, and B. Sacépé, Absence of edge reconstruction for quantum Hall edge channels in graphene devices, Sci. Adv. **9**, eadf7220 (2023).

[51] J. Yu, H. Han, K. G. Wolinski, R. Fan, A. S. Mohammadi, T. Wang, T. Wang, L. Cohen, K. Watanabe, T. Taniguchi, A. F. Young, M. P. Zaletel, and A. Yazdani, Visualizing interaction-driven restructuring of quantum Hall edge states, Nature **648**, 585 (2025).

[52] M. Wassermeier, J. Oshinowo, J. P. Kotthaus, A. H. MacDonald, C. T. Foxon, and J. J. Harris, Edge magnetoplasmons in the fractional-quantum-Hall-effect regime, Phys. Rev. B **41**, 10287(R) (1990).

[53] X. G. Wen, Gapless boundary excitations in the quantum Hall states and in the chiral spin states, Phys. Rev. B **43**, 11025 (1991).

[54] A. M. Chang, Chiral Luttinger liquids at the fractional quantum Hall edge, Rev. Mod. Phys. **75**, 1449 (2003).

[55] D. B. Chklovskii, B. I. Shklovskii, and L. I. Glazman, Electrostatics of edge channels, Phys. Rev. B **46**, 4026 (1992).

[56] P. G. Silvestrov and K. B. Efetov, Charge accumulation at the boundaries of a graphene strip induced by a gate voltage: Electrostatic approach, Phys. Rev. B **77**, 155436 (2008).

[57] D. B. Mast, A. J. Dahm, and A. L. Fetter, Observation of bulk and edge magnetoplasmons in a two-dimensional electron fluid, Phys. Rev. Lett. **54**, 1706 (1985).

[58] D. C. Glattli, E. Y. Andrei, G. Deville, J. Poitrenaud, and F. I. B. Williams, Dynamical Hall effect in a two-dimensional classical plasma, Phys. Rev. Lett. **54**, 1710 (1985).

[59] H. Yan, Source data for “Probing Local Density Response of Quantum Hall Bulk and Edge States with Microwave Microscopy,” Zenodo (2026), https://doi.org/10.5281/zenodo.24331625.

# Supplemental Material for

# Probing Local Density Response of Quantum Hall Bulk and Edge States with Microwave Microscopy

Hongtao Yan[1,*], Shangyi S. Guo[1,*], Anzhuoer Li[1,*], Liangjun Qi[1], Kaile Wang[1], Shaopeng Feng[1], Xinglu Que[1], Sirapas Tangton[1], Rui Chen[1], Shizai Chu[1], Kenji Watanabe[2], Takashi Taniguchi[3], Allan H. MacDonald[1,†], J.I.A. Li[1,‡], Keji Lai[1,§]

[1] Department of Physics, The University of Texas at Austin, Austin, Texas 78712, USA

[2] Research Center for Electronic and Optical Materials, National Institute for Materials Science, 1-1 Namiki, Tsukuba 305-0044, Japan

[3] Research Center for Materials Nanoarchitectonics, National Institute for Materials Science, 1-1 Namiki, Tsukuba 305-0044, Japan

[*] These authors contributed equally to this work.

[†] Contact author: macdpc@physics.utexas.edu

[‡] Contact author: jia.li@austin.utexas.edu

[§] Contact author: kejilai@physics.utexas.edu

# S1. Reproducibility of MIM response in multiple devices

We used microwave impedance microscopy (MIM) to study three monolayer graphene devices with back gates, D1–D3, whose optical images and layer structures are shown in Fig. S1(a). All experimental data in the main text were obtained from D1. The bulk signals of D2 measured versus gate voltage at a perpendicular magnetic field $B$ = 8 T [Fig. S1(b)] show pronounced MIM-Im minima at integer quantum Hall (QH) fillings, while MIM-Re shows peaks or dips at different fillings. The scatter plot in Fig. S1(c) also deviates from the conventional response based only on conductivity, as in D1. Figure S1(d) shows MIM-Im and MIM-Re images versus gate voltage across the natural graphene edge of D3, measured in a separate dilution refrigerator at $B$ = 6 T. The main edge features in D3 match those in D1, including the absence of an edge peak at $\nu = 0$, sharp edge peaks at $\nu = 1$ and 2, and broad peak-like features in MIM-Im far from integer fillings. Overall, these measurements demonstrate the reproducibility of the bulk and edge MIM responses across devices.

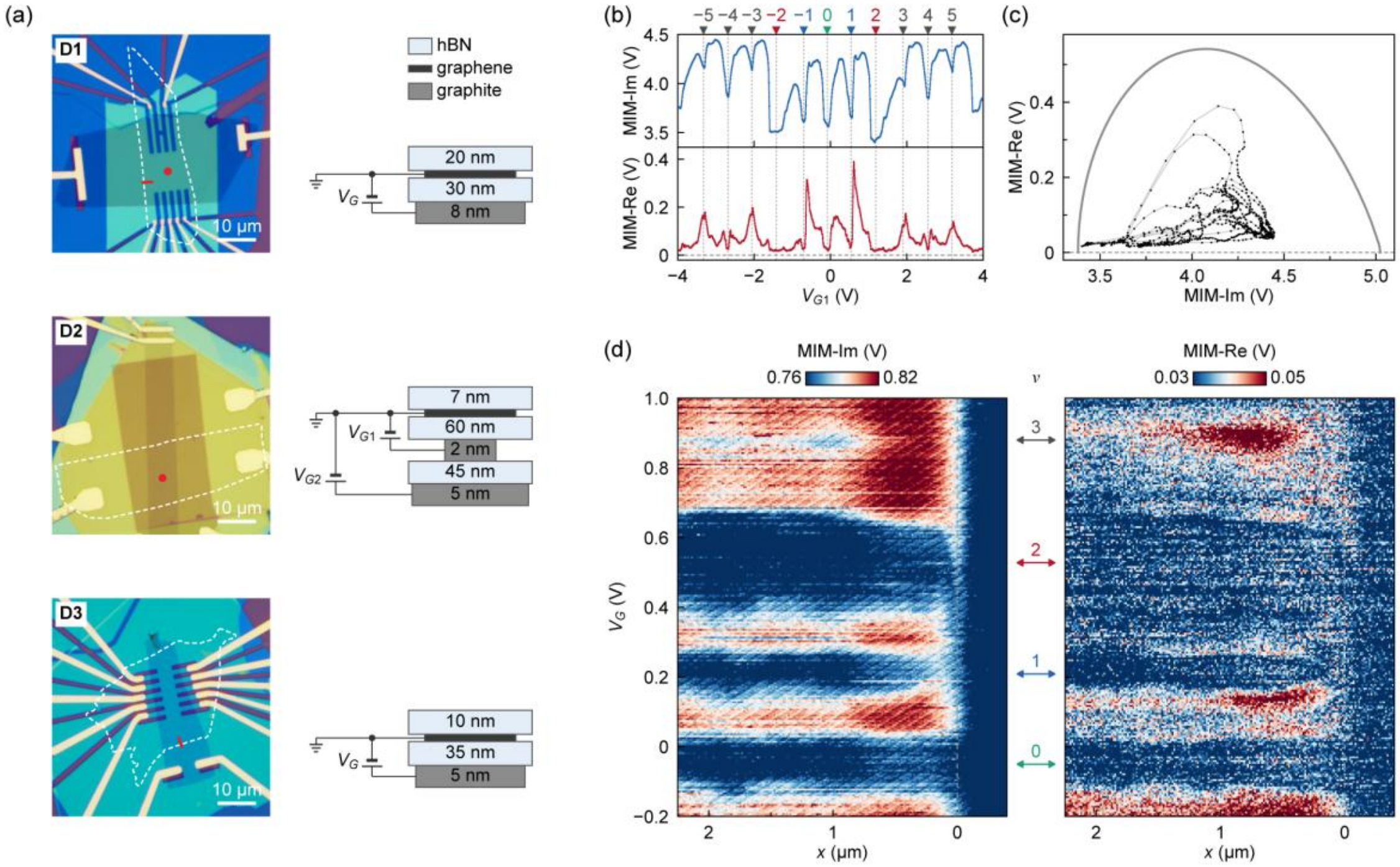

**Figure S1. Reproducibility of the MIM response in multiple devices.** **(a)** Optical images (left) and layer structures (right) of devices D1–D3. White dashed lines indicate the contours of original graphene flakes. Red dots and red lines mark the positions for bulk and line profile measurements, respectively. D2 has an inner graphite gate ($V_{G1}$) and an outer graphite gate ($V_{G2}$). The measurements were performed in the inner gate region. Scale bars: 10 µm. **(b)** MIM-Im (top) and MIM-Re (bottom) of D2 versus $V_{G1}$ at $B$ = 8 T. Triangles mark integer filling factors $\nu$. **(c)** MIM-Re versus MIM-Im scatter plot for the data in (b). The gray curve shows the finite element analysis (FEA) result based on the conductivity-only model, which is scaled and shifted for comparison. **(d)** MIM-Im (left) and MIM-Re (right) images of D3 versus gate voltage and position across the natural graphene edge ($x$ = 0) at $B$ = 6 T. Arrows mark $\nu$ = 0, 1, 2, and 3.

## S2. General density response theory of MIM

The MIM response is characterized by the complex tip-sample admittance, whose contribution from the sample is governed by the dynamical density-density response and the electrostatic coupling to the tip. In this section, we derive the bulk MIM response from the density response framework and obtain its local long wavelength form in terms of quantum capacitance $c_q$ and longitudinal conductivity $\sigma_{xx}$.

We represent the tip by a point charge $Q_t$ at position $\mathbf{r}_t$. The source drives the tip at microwave frequency $f$, with complex voltage amplitude $V_t$ and angular frequency $\omega = 2\pi f$. The tip charge oscillates as $Q_t(t) \propto e^{i\omega t}$, and all microwave potentials, densities, and currents below share this time dependence, so $\partial_t \rightarrow i\omega$. The corresponding response transform uses $e^{-i\omega t}$. Let $G(\mathbf{r}, \mathbf{r}_t)$ be the electrostatic potential at sample position $\mathbf{r}$ per unit charge on the tip. The surrounding dielectrics and conductors determine $G$. The external potential is $V_{\text{ext}}(\mathbf{r}) = Q_t G(\mathbf{r}, \mathbf{r}_t)$ and the electron potential energy perturbation is $\delta u_{\text{ext}}(\mathbf{r}) = -eV_{\text{ext}}(\mathbf{r})$, where $e$ is the elementary charge. Throughout this section, $n$ represents the electron number density per unit area, and $\delta n$ is its induced change. The corresponding sheet charge density is $\rho_{2\text{D}} = -e\delta n$. The density response follows from the Kubo formula [1]:

$$
\begin{aligned}
\chi(\mathbf{r}, \mathbf{r}'; t) &= -\frac{i}{\hbar} \Theta(t) \langle [\hat{n}(\mathbf{r}, t), \hat{n}(\mathbf{r}', 0)] \rangle, \\
\chi(\mathbf{r}, \mathbf{r}'; \omega) &= \int_0^{\infty} dt \, e^{-i\omega t} \chi(\mathbf{r}, \mathbf{r}'; t), \\
\delta n(\mathbf{r}, \omega) &= -e \int d\mathbf{r}' \, \chi(\mathbf{r}, \mathbf{r}'; \omega) V_{\text{ext}}(\mathbf{r}', \omega).
\end{aligned}
\tag{S2.1}
$$

Here $\chi$ denotes the retarded density-density response function for electron number density, defined with respect to electron potential energy. The induced sheet charge produces a potential at the tip:

$$
V_{\text{ts}} = \int d\mathbf{r} \, G(\mathbf{r}_t, \mathbf{r}) \rho_{2\text{D}}(\mathbf{r}) = e^2 Q_t \int d\mathbf{r} \, d\mathbf{r}' \, G(\mathbf{r}_t, \mathbf{r}) \chi(\mathbf{r}, \mathbf{r}'; \omega) G(\mathbf{r}', \mathbf{r}_t). \tag{S2.2}
$$

With the tip drive voltage $V_t$ maintained by the source, the scalar tip capacitance model gives $Q_t = C_t(V_t - V_{\text{ts}})$, where $C_t$ is the capacitance between the tip and ground. The compensating charge is $\delta Q_t = Q_t - C_t V_t = -C_t V_{\text{ts}}$, and the current directed into the tip is $I_{\text{ts}} = i\omega \delta Q_t = -i\omega C_t V_{\text{ts}}$. Substituting $V_{\text{ts}}$ from Eq. (S2.2) gives

$$
Y_{\text{ts}}(\omega) = \frac{I_{\text{ts}}}{V_t} \approx -i\omega e^2 C_t^2 \int d\mathbf{r} \, d\mathbf{r}' \, G(\mathbf{r}_t, \mathbf{r}) \chi(\mathbf{r}, \mathbf{r}'; \omega) G(\mathbf{r}', \mathbf{r}_t). \tag{S2.3}
$$

The last step assumes weak feedback, $|C_t V_{\text{ts}} / Q_t| \ll 1$, so $Q_t \approx C_t V_t$. The resulting expression agrees with Ref. [2] and corresponds to Eq. (1) of the main text.

For a translationally invariant bulk, $\chi(\mathbf{r}, \mathbf{r}'; \omega)$ depends on $\mathbf{r} - \mathbf{r}'$. The admittance can then be expressed in momentum space as an integral over the in-plane wavevector $\mathbf{q}$:

$$
Y_{\text{ts}}(\omega) \approx -i\omega e^2 C_t^2 \int \frac{d^2\mathbf{q}}{(2\pi)^2} \, G(\mathbf{q}) \chi(\mathbf{q}, \omega) G(-\mathbf{q}), \tag{S2.4}
$$

which is Eq. (2) of the main text, showing that MIM probes density fluctuations over a weighted range of finite wavevectors. The longitudinal direct current (dc) conductivity alone does not specify this density response.

To identify the static and dynamical contributions, we expand the inverse bulk density response at low frequency. At fixed nonzero $q = |\mathbf{q}|$, provided the static response is nonzero and its inverse is regular at $\omega = 0$,

$$\chi^{-1}(\mathbf{q}, \omega) = \chi^{-1}(\mathbf{q}, 0) + \omega \left. \frac{\partial \chi^{-1}(\mathbf{q}, \omega)}{\partial \omega} \right|_{\omega=0} + \mathrm{O}(\omega^2). \tag{S2.5}$$

In the local approximation for a compressible diffusive bulk, we use the $q \rightarrow 0$ thermodynamic limit of $\chi(\mathbf{q}, 0)$ while retaining the transport dynamics at finite $q$. The finite tip size and separation between the tip and graphene suppress large wavevectors, supporting this spatial approximation when the probe dimensions exceed the relevant microscopic electronic lengths. With $\mu$ denoting the chemical potential in energy units, the quantum capacitance per unit area is

$$c_q = e^2 \frac{\partial n}{\partial \mu}, \qquad \chi(\mathbf{q} \rightarrow \mathbf{0}, 0) \approx -\frac{\partial n}{\partial \mu} = -\frac{c_q}{e^2}, \tag{S2.6}$$

where the static limit $\omega \rightarrow 0$ is taken before the long wavelength limit $q \rightarrow 0$.

Using $\delta n = \chi \, \delta u_{\mathrm{ext}}$ for each Fourier component, we express the local chemical potential change as $e^2 \delta n / c_q$. Within the local diffusive approximation, the longitudinal charge current density $\mathbf{J}$ obeys

$$\mathbf{J} = \frac{\sigma_{xx}}{e} \nabla_{\parallel} \left( \delta u_{\mathrm{ext}} + \frac{e^2}{c_q} \delta n \right), \tag{S2.7}$$

where $\nabla_{\parallel}$ is the in-plane gradient operator and $\sigma_{xx}$ is the longitudinal dc sheet conductivity. For a Fourier component with $\mathbf{q}$ along $x$, charge conservation $i\omega\rho_{2\mathrm{D}} + \nabla_{\parallel} \cdot \mathbf{J} = 0$ gives

$$i\omega\delta n + \frac{q^2 \sigma_{xx}}{e^2} \left( \delta u_{\mathrm{ext}} + \frac{e^2}{c_q} \delta n \right) = 0. \tag{S2.8}$$

Using $\delta u_{\mathrm{ext}} / \delta n = \chi^{-1}$ and differentiating Eq. (S2.8) at fixed $q$ yields

$$\left. \frac{\partial \chi^{-1}(\mathbf{q}, \omega)}{\partial \omega} \right|_{\omega=0} \approx -\frac{ie^2}{q^2 \sigma_{xx}}. \tag{S2.9}$$

Substituting this coefficient and the static response into Eq. (S2.5) gives

$$\chi^{-1}(\mathbf{q}, \omega) \approx \chi^{-1}(\mathbf{q}, 0) - \frac{ie^2 \omega}{q^2 \sigma_{xx}} \approx -\frac{e^2}{c_q} - \frac{ie^2 \omega}{q^2 \sigma_{xx}}. \tag{S2.10}$$

Inverting Eq. (S2.10) gives the diffusive density response, corresponding to Eq. (3) of the main text:

$$\chi(\mathbf{q}, \omega) \approx -\frac{c_q}{e^2} \frac{\sigma_{xx} q^2}{\sigma_{xx} q^2 + i\omega c_q} = -\frac{1}{ie^2 \omega} [(i\omega c_q)^{-1} + (q^2 \sigma_{xx})^{-1}]^{-1}. \tag{S2.11}$$

For a point tip at height $z_t$ above an ungated isotropic sheet in a homogeneous medium of absolute permittivity $\varepsilon = \varepsilon_0 \varepsilon_r$, the electrostatic Green’s function kernel is

$$G(\mathbf{q}) = \frac{e^{-q z_t}}{2 \varepsilon q}. \tag{S2.12}$$

Here, $\varepsilon_0$ is the vacuum permittivity and $\varepsilon_r$ is the relative permittivity. Substituting Eqs. (S2.11) and (S2.12) into Eq. (S2.4) and performing the angular integral gives

$$Y_{\text{ts}}(\omega) \approx -\frac{i \omega e^2 C_t^2}{8 \pi \varepsilon^2} \int_{q_0}^{\infty} \frac{dq}{q} \, e^{-2 q z_t} \chi(q, \omega) \approx \frac{i \omega C_t^2 c_q \sigma_{xx}}{8 \pi \varepsilon^2} \int_{q_0}^{\infty} dq \, \frac{q \, e^{-2 q z_t}}{\sigma_{xx} q^2 + i \omega c_q}, \tag{S2.13}$$

where $q_0 \sim L^{-1}$ is an effective lower cutoff associated with the finite lateral extent $L$ of the homogeneous bulk region. The analytical result in Eq. (S2.13) assumes a point tip and a homogeneous dielectric background.

The bulk calculation above uses translational symmetry to express Eq. (S2.3) in momentum space. The underlying relation in real space does not require this symmetry and also applies near an edge, with $\chi$ and $G$ evaluated for the edge geometry, as developed in Sec. S8. For quantitative modeling of the bulk response, the next section solves the local $c_q$ and $\sigma_{xx}$ charging equations self-consistently by FEA, including the Hartree feedback neglected in the local analytical approximation.

## S3. Finite element analysis of the MIM bulk response

FEA implements the density response theory through coupled electrostatic and charge transport equations. We first derive the governing equations, then describe the axisymmetric bulk model and tapping mode detection. The resulting response library maps the measured MIM-Re and MIM-Im signals onto $c_q$ and $\sigma_{xx}$, from which carrier density, chemical potential, and thermodynamic gaps can be extracted.

### S3.1. FEA implementation of the density response theory

We derive the FEA equations for quantum charge storage and longitudinal transport from local thermodynamics, drift and diffusion currents, and charge conservation. A spatially uniform Hall conductivity does not contribute to charge accumulation in the axisymmetric bulk. The bulk response library is thus parameterized by $\sigma_{xx}$ and $c_q$. For a small density perturbation $\delta n$ about equilibrium, the definition of quantum capacitance per unit area and the generalized Einstein relation give

$$c_q = e^2 \frac{\partial n}{\partial \mu}, \qquad \delta n = \frac{c_q}{e^2} \delta\mu, \qquad \sigma_{xx} = e^2 D \frac{\partial n}{\partial \mu} = D c_q, \tag{S3.1}$$

where $D$ is the in-plane diffusion constant, and $\delta\mu$ is the small change in chemical potential expressed in energy units. The total quasistatic potential $V$ includes contributions from the external drive and induced charge. The in-plane sheet charge current density $\mathbf{J}$ contains both drift current $\mathbf{J}_{\mathrm{dr}}$ in the electric field and diffusion current $\mathbf{J}_{\mathrm{diff}}$ caused by the density gradient,

$$\mathbf{J}_{\mathrm{dr}} = \sigma_{xx} \mathbf{E}_{\parallel} = -\sigma_{xx} \nabla_{\parallel} V, \qquad \mathbf{J}_{\mathrm{diff}} = eD \nabla_{\parallel} \delta n = eD \frac{\partial n}{\partial \mu} \nabla_{\parallel} \delta\mu = \frac{\sigma_{xx}}{e} \nabla_{\parallel} \delta\mu. \tag{S3.2}$$

The Einstein relation expresses both contributions to the current in terms of the same conductivity. We define the electrochemical potential in voltage units as $U = V - \delta\mu/e$, so the sum becomes

$$\mathbf{J} = \mathbf{J}_{\mathrm{dr}} + \mathbf{J}_{\mathrm{diff}} = -\sigma_{xx} \nabla_{\parallel} V + \frac{\sigma_{xx}}{e} \nabla_{\parallel} \delta\mu = -\sigma_{xx} \nabla_{\parallel} U. \tag{S3.3}$$

The same definition relates the two potentials to the induced sheet charge density,

$$\rho_{\mathrm{2D}} = -e\delta n = -\frac{c_q}{e} \delta\mu = c_q (U - V). \tag{S3.4}$$

Charge conservation requires $\partial \rho_{\mathrm{2D}}/\partial t + \nabla_{\parallel} \cdot \mathbf{J} = 0$. With time dependence $e^{i\omega t}$ and $\omega = 2\pi f$, this becomes $i\omega\rho_{\mathrm{2D}} + \nabla_{\parallel} \cdot \mathbf{J} = 0$. Substituting the current and charge expressions yields

$$\nabla_{\parallel} \cdot (\sigma_{xx} \nabla_{\parallel} U) - i\omega c_q (U - V) = 0. \tag{S3.5}$$

The first term in Eq. (S3.5) describes the transport needed to supply and remove charge, while the second term describes the local quantum charge storage. For uniform $c_q$ and $\sigma_{xx}$, combining the Fourier component of Eq. (S3.5) at in-plane wavevector $\mathbf{q}$ with Eq. (S3.4) gives $i\omega\rho_{\mathrm{2D}} = -[(i\omega c_q)^{-1} + (q^2 \sigma_{xx})^{-1}]^{-1} V$. This relation describes a local series network of resistors and capacitors (RC), as in Eq. (S2.11) [Eq. (3) of the main text], with quantum charge storage set by $c_q$ and longitudinal conduction by $\sigma_{xx}$, as illustrated in Fig. 2(b) of the main text.

In the finite element formulation, $U$ is governed by Eq. (S3.5), while the total quasistatic potential $V$ is determined by the field equations. The induced sheet charge density $\rho_{2\mathrm{D}} = c_q(U - V)$ couples the transport equations to the field solution through the current source per unit area $i\omega\rho_{2\mathrm{D}}$. With the tip held at a fixed drive voltage, the coupled equations determine $U$, $V$, and the induced charge self-consistently, as illustrated in Fig. S2.

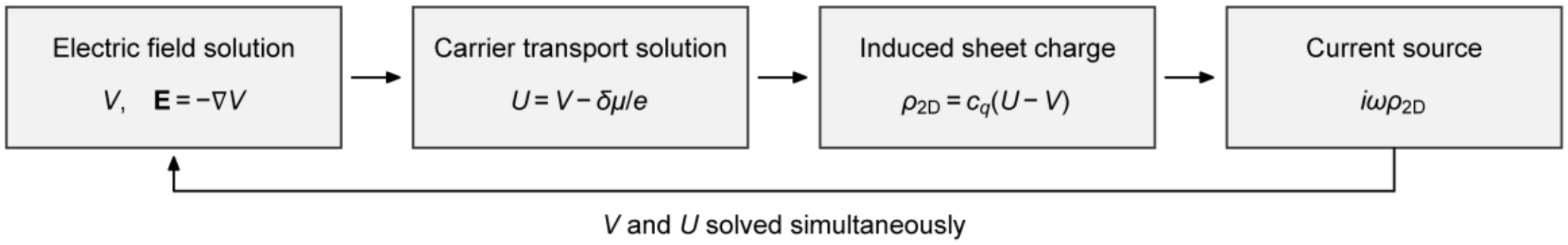

**Figure S2. Self-consistent coupling in the finite element model.** The field and carrier equations are solved simultaneously for the total potential $V$ and electrochemical potential $U$. The difference $U - V$ determines the induced sheet charge density $\rho_{2\mathrm{D}}$, which feeds back into the field equation through a current source per unit area.

Table S1 compares the potential and charge storage relations in the theoretical and finite element descriptions. Here $V_{\mathrm{ext}}$ denotes the external potential at the sample, while $V$ is the total potential obtained from the self-consistent FEA solution, including the contribution from the induced charge.

**Table S1. Comparison between density response theory and finite element formulation.**

| Physical relation | Density response description | Numerical formulation |
| --- | --- | --- |
| Electrochemical driving energy | $\delta u_{\mathrm{ext}} + \delta\mu = -eV_{\mathrm{ext}} + \delta\mu$ | $-eU = -eV + \delta\mu$ |
| Local charge storage | $\delta\mu = e^2\delta n/c_q, \rho_{2\mathrm{D}} = -e\delta n$ | $\rho_{2\mathrm{D}} = c_q(U - V)$ |

The electric field is calculated with the tip at $V = V_t$, grounded boundaries at $V = 0$, and electrical insulation on the remaining external boundaries. For carrier transport, an ideal reservoir imposes $U = 0$ at the contact, while the electric potential $V$ there is determined by the coupled field solution. The remaining carrier boundaries have zero normal current.

## S3.2. COMSOL implementation of the bulk model

The bulk model uses a 2D axisymmetric geometry in COMSOL Multiphysics with the AC/DC Module. The geometry of the tip and sample is shown in Fig. S3.

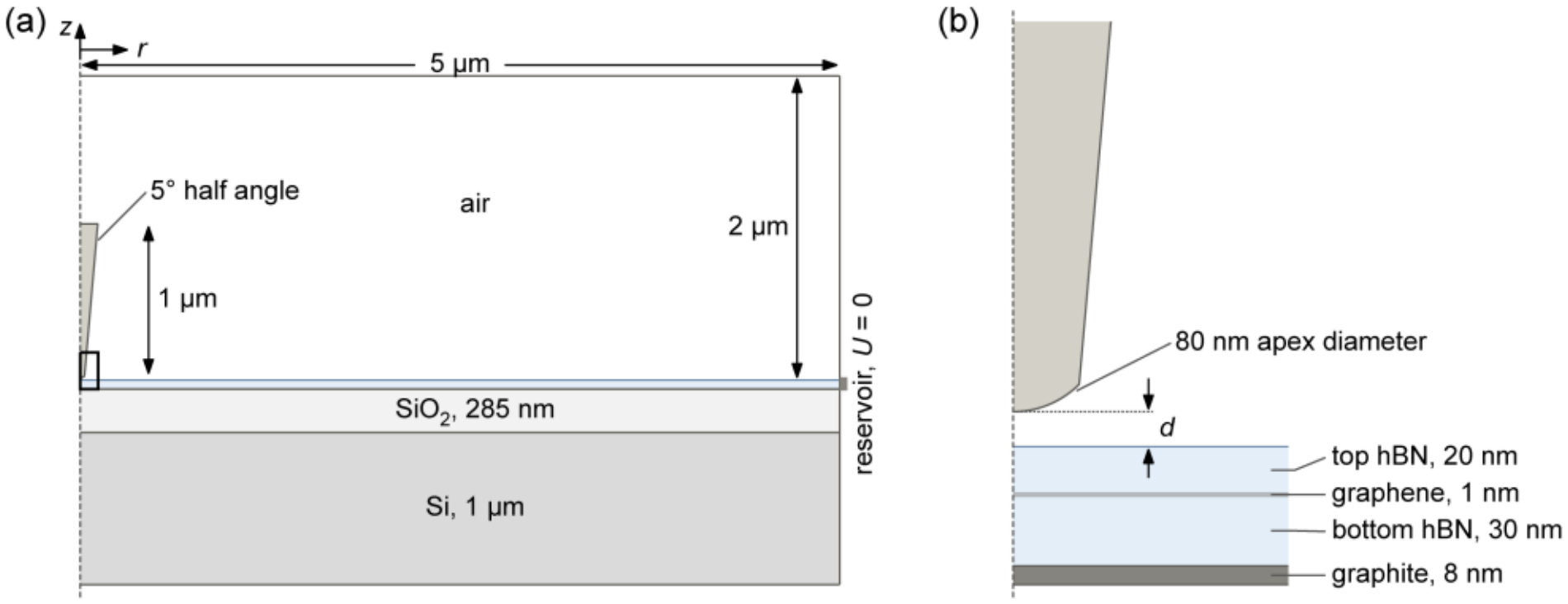

**Figure S3. Axisymmetric geometry of the bulk simulation. (a)** Computational domain extending 5 μm radially from $r = 0$, with a 2 μm air region above the sample. The tip has a 1 μm conical shank with a 5° half angle. The outer graphene boundary is connected to the electrochemical reservoir ($U = 0$). **(b)** Enlarged view of the boxed region, showing the 80 nm apex diameter and layer thicknesses. The gap $d$ is measured from the lowest tip point to the top surface of the hexagonal boron nitride (hBN) layer.

The model uses the following material parameters. $SiO_2$ is assigned a relative permittivity $\varepsilon_r = 3.9$ and conductivity $\sigma = 0$. For hBN, $\varepsilon_{r,\parallel} = 6.9$, $\varepsilon_{r,\perp} = 3.5$, and $\sigma = 0$. The tip, graphite, and Si are assigned a conductivity $\sigma = 10^9\ \mathrm{S\,m^{-1}}$ to approximate equipotential conductors. The absolute permittivity is $\varepsilon = \varepsilon_0 \varepsilon_r$, with $\varepsilon_r$ a tensor in anisotropic domains. Assigning the hBN background permittivity to the graphene layer avoids artificial dielectric contrast from its finite numerical thickness. Its transport and charge storage parameters are the longitudinal volume conductivity $\sigma_{xx,\mathrm{3D}}$ in $\mathrm{S\,m^{-1}}$ and quantum capacitance density $c_{q,\mathrm{3D}}$ in $\mathrm{F\,m^{-3}}$. In the simulation, graphene is assigned a thickness $t_g = 1$ nm, with its sheet conductivity and quantum capacitance related to the volume coefficients by

$$\sigma_{xx} = t_g \sigma_{xx,\mathrm{3D}}, \qquad c_q = t_g c_{q,\mathrm{3D}}. \tag{S3.6}$$

The material parameters are defined under **Global Definitions > Parameters**, and the two carrier parameters are varied in the parametric sweep.

The surrounding electric field is calculated using **Electric Currents**, added from **AC/DC > Electric Fields and Currents** and applied to all domains. This interface solves for the total potential $V$ through

$$\mathbf{E} = -\nabla V, \qquad \mathbf{J}_{\mathrm{ec}} = \sigma_{\mathrm{3D}} \mathbf{E} + i\omega\varepsilon \mathbf{E}, \qquad \nabla \cdot \mathbf{J}_{\mathrm{ec}} = Q_j, \tag{S3.7}$$

where $\sigma_{\mathrm{3D}}$ is the ordinary volume conductivity assigned to each region in the field interface. The default Current Conservation node uses the material properties defined above. A separate Current Conservation node for graphene sets its ordinary conductivity tensor to zero and retains the assigned background dielectric tensor.

We introduce the charge transport partial differential equation (PDE) through **Add Physics > Mathematics > PDE Interfaces > Coefficient Form PDE** and restrict its domain selection to graphene. The dependent variable is the electrochemical potential $U$, with units of $\mathrm{V}$, and the PDE source term has units of $\mathrm{A\,m^{-2}}$. For the axisymmetric geometry, Eq. (S3.5) becomes

$$\frac{1}{r}\frac{\partial}{\partial r}\left(r\sigma_{xx,\mathrm{3D}}\frac{\partial U}{\partial r}\right) - i\omega c_{q,\mathrm{3D}}(U - V) = 0. \tag{S3.8}$$

The Coefficient Form PDE interface uses ordinary partial derivatives and does not automatically apply the axisymmetric coordinate transformation. Multiplying Eq. (S3.8) by $-r$ gives the coefficient form $-\nabla \cdot (\mathbf{c}\nabla U) + aU = f_{\mathrm{PDE}}$. The mass and damping coefficients $e_a$ and $d_a$, together with all components of the flux and convection coefficients $\boldsymbol{\alpha}$, $\boldsymbol{\beta}$, and $\boldsymbol{\gamma}$, are set to zero. The nonzero entries $c_{rr}$, $a$, and $f_{\mathrm{PDE}}$ have units S, $\mathrm{S\,m^{-2}}$, and $\mathrm{A\,m^{-2}}$, respectively. Their factors of $r$ supply the cylindrical weighting, while the zero axial diffusion coefficient confines carrier transport to the graphene plane. With $\omega = 2\pi f$, the coefficients entered in the Coefficient Form PDE node are

$$\mathbf{c} = \begin{pmatrix} r\sigma_{xx,\mathrm{3D}} & 0 \\ 0 & 0 \end{pmatrix}_{(r,z)}, \qquad a = i\omega r c_{q,\mathrm{3D}}, \qquad f_{\mathrm{PDE}} = i\omega r c_{q,\mathrm{3D}} V. \tag{S3.9}$$

The induced volume charge density feeds back into the field solution through a **Current Source** node under Electric Currents, applied only to graphene as

$$\rho_{\mathrm{3D}} = c_{q,\mathrm{3D}}(U - V), \qquad Q_j = i\omega\rho_{\mathrm{3D}}, \tag{S3.10}$$

where $\rho_{\mathrm{2D}} = t_g\rho_{\mathrm{3D}}$. The volume source has units $\mathrm{A\,m^{-3}}$ and contains no factor $r$, because Electric Currents handles the axisymmetric weighting internally. The PDE source depends on $V$, while the field source depends on $U - V$, coupling the two interfaces. The two interfaces are solved simultaneously in a frequency domain study, implementing the self-consistent coupling illustrated in Fig. S2.

Boundary conditions are imposed separately for the electric field and charge transport. Terminal 1 sets the entire tip to $V = 1\,\mathrm{V}$. Terminal 2 grounds the top, bottom, and outer radial boundaries, excluding the graphene segment. The outer graphene boundary uses **Electric Insulation** in **Electric Currents**. **Axial Symmetry** applies at $r = 0$, with electrical continuity at internal material interfaces. For charge transport, a Dirichlet condition sets $U = 0$ at the outer radial graphene boundary, representing the grounded sample contact. The remaining graphene boundaries use **Zero Flux**, i.e., $\hat{\mathbf{n}} \cdot (\mathbf{c}\nabla U) = 0$. The same physical boundaries are selected at each tip height.

A frequency domain Parametric Sweep calculates the admittance for all combinations of $\sigma_{xx,\mathrm{3D}}$, $c_{q,\mathrm{3D}}$, and the gap $d$ between the tip and sample. The real and imaginary parts of $Y_{11} = I_{\mathrm{tip}}/V_t$ are obtained through **Results > Derived Values > Global Evaluation**. The height dependence provides the tapping signal described below. Multiplying the two volume parameters by $t_g$ gives the sheet quantities $\sigma_{xx}$ and $c_q$ used in the main text.

### S3.3. Extraction of $\sigma_{xx}$ and $c_q$ from MIM signals

In our tapping mode measurements, the tip oscillates above the sample surface with a separation given by

$$d(\theta) = d_{\mathrm{min}} + A(1 + \cos\theta), \qquad \theta = \Omega t, \tag{S3.11}$$

where $A$ is the oscillation amplitude, $d_{\mathrm{min}}$ is the minimum separation between the tip and surface, and $\Omega$ is the mechanical angular frequency. Coherent in-phase and quadrature demodulation at microwave frequency $f$ separates the reactive and dissipative signal components. Demodulating these components at the tapping angular frequency $\Omega$ gives MIM-Im and MIM-Re, respectively, and suppresses backgrounds independent of height.

The simulations use a microwave frequency $f = 2.86$ GHz. For each pair of $\sigma_{xx}$ and $c_q$, the admittance is evaluated at separations of 0 to 20 nm between the tip and surface, corresponding to $A = 10$ nm and $d_{\mathrm{min}} = 0$. The volume conductivity $\sigma_{xx,\mathrm{3D}}$ and quantum capacitance density $c_{q,\mathrm{3D}}$ are swept from $10^{-2}$ to $10^{8}\ \mathrm{S\,m^{-1}}$ and from $10^{4}$ to $10^{9}\ \mathrm{F\,m^{-3}}$, respectively. For $t_g = 1$ nm, these ranges correspond to the sheet conductivity $10^{-5} \leq \sigma_{xx} \leq 10^{5}\ \mathrm{\mu S}$ and quantum capacitance per unit area $10^{-3} \leq c_q \leq 10^{2}\ \mathrm{\mu F\,cm^{-2}}$. We reconstruct the admittance over one tapping cycle from its height dependence and use a fast Fourier transform to extract the first harmonic at $\Omega$, obtaining the simulated MIM-Re and MIM-Im signals in Figs. 2(c) and 2(d) of the main text.

The simulated response maps distinguish the effects of $\sigma_{xx}$ and $c_q$ [Figs. 2(c) and 2(d) of the main text]. At fixed $c_q$, increasing $\sigma_{xx}$ traces a dome: MIM-Im rises toward saturation, whereas MIM-Re passes through a maximum and returns toward zero. Decreasing $c_q$ shrinks the dome toward the origin. The two parameters are most readily resolved in the charging crossover, where the response changes appreciably both along and between trajectories. At high conductivity, the response becomes insensitive to further increases in $\sigma_{xx}$, while the endpoint still depends on finite $c_q$. At large $c_q$, neighboring trajectories converge toward the limiting curve, reducing sensitivity to $c_q$. Near the origin, crowded trajectories also limit reliable separation of the two parameters.

The measured signals are calibrated to the simulated scale with a common gain factor $s$ for both channels and an additive MIM-Im offset $b_{\mathrm{Im}}$ for the capacitive background. The calibrated signals are $S_{\mathrm{Re,nor}} = sS_{\mathrm{Re,meas}}$ and $S_{\mathrm{Im,nor}} = sS_{\mathrm{Im,meas}} + b_{\mathrm{Im}}$. The substrate without graphene provides the insulating reference, while highly compressible bulk graphene (in our case taken at $B = 0$ T and $V_G = 1$ V) provides the conducting reference. The same values of $s$ and $b_{\mathrm{Im}}$ are used throughout the parameter extraction.

In incompressible regions where MIM-Re lies within the noise floor, we use zero as the lower bound and adopt detection limits of $c_q = 0.019\ \mathrm{\mu F\,cm^{-2}}$ and $\sigma_{xx} = 0.0043\ \mathrm{\mu S}$ as the upper bounds. These limits are determined from the simulated response curves using the upper edge of the experimental MIM-Re noise band (0.035 V). The $c_q$ limit occurs when the dome maximum reaches this threshold. The $\sigma_{xx}$ limit is the smallest conductivity at which the rising branch reaches the threshold across all curves at fixed $c_q$. Figure 2(e) of the main text plots these upper limits. Outside these regions, the calibrated MIM-Im and MIM-Re signals are simultaneously matched to the simulated responses to determine $\sigma_{xx}$ and $c_q$.

## S4. Extraction of thermodynamic parameters

We use the extracted quantum capacitance $c_q$ to reconstruct the chemical potential and determine thermodynamic gaps. The gate voltage $V_G$ accounts for the electrostatic drop across the bottom hBN and the change in chemical potential,

$$V_G - V_0 = \frac{en}{c_b} + \frac{\mu}{e}, \qquad c_b = \frac{\varepsilon_0 \varepsilon_{r,\perp}}{d_b}, \tag{S4.1}$$

where $n$ is the carrier density per unit area, $\mu$ is the chemical potential, $c_b$ is the bottom gate capacitance per unit area, and $d_b$ is the bottom hBN thickness. The reference $V_0$ is chosen at charge neutrality, with $n = \mu = 0$. Differentiating Eq. (S4.1) using $c_q = e^2(\partial n/\partial \mu)$ gives

$$\frac{d\mu}{dV_G} = \frac{ec_b}{c_b + c_q}. \tag{S4.2}$$

Integrating Eq. (S4.2) over gate voltage gives the chemical potential, with $V_G'$ denoting the integration variable:

$$\mu(V_G) = \int_{V_0}^{V_G} \frac{ec_b}{c_b + c_q(V_G')} \, dV_G'. \tag{S4.3}$$

The carrier density follows from Eq. (S4.1). The filling factor $\nu = 2\pi\hbar n/(eB)$, where $B$ is the perpendicular magnetic field, then gives the reconstructed $\mu(\nu)$ shown in Fig. 2(f) of the main text.

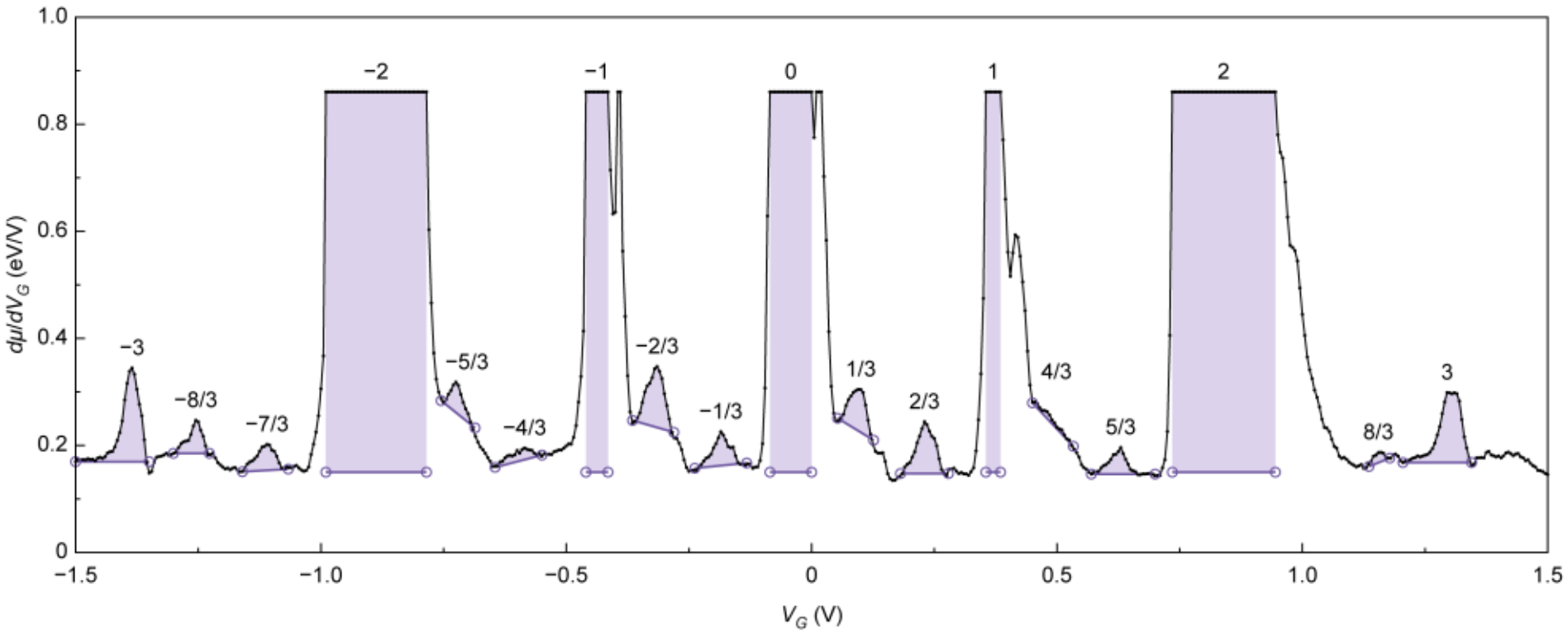

**Figure S4. Thermodynamic gap extraction.** $d\mu/dV_G$ versus $V_G$, calculated from the quantum capacitance in Fig. 2(e) of the main text. Labels indicate filling factors. Purple lines show the backgrounds, and open circles mark the integration boundaries. Shaded areas above the backgrounds give the chemical potential jumps $\Delta\mu$ reported as thermodynamic gaps in Fig. 2(g). The flat tops at $\nu = 0, \pm 1, \pm 2$ reflect the assigned $c_q$ detection limit.

At an incompressible filling, the chemical potential crosses a gap while the carrier density changes little. We subtract the smooth variation in neighboring compressible regions to isolate the excess chemical potential step $\Delta\mu$, as illustrated in Fig. S4. With $V_G^-$ and $V_G^+$ denoting the lower and upper integration boundaries around each peak, the thermodynamic gap is

$$\Delta\mu = \int_{V_G^-}^{V_G^+} \left[ \frac{d\mu}{dV_G} - \mathcal{B}(V_G) \right] dV_G, \tag{S4.4}$$

where $\mathcal{B}(V_G)$ is the smooth background in $d\mu/dV_G$. For $\nu = 0, \pm 1, \pm 2$, the integration window covers the main flat top, with $c_q$ set to the detection limit from Sec. S3.3. We use a constant background of 0.15 eV/V estimated from the neighboring compressible regions. For the other fillings, we use a linear background defined by the resolved peak bases.

Uncertainty in the gaps comes from limited sensitivity to $c_q$, background subtraction, and the integration interval. For $\nu = 0, \pm 1, \pm 2$, unresolved $c_q$ values leave $d\mu/dV_G$ on the flat top uncertain over approximately 0.86 to 1 eV/V. For these plateaus, we vary the constant background $\mathcal{B}(V_G)$ subtracted from $d\mu/dV_G$ by 0.01 eV/V around the adopted value of 0.15 eV/V. We also test integration windows shortened by about 15% at each end, since small but finite $c_q$ and $\sigma_{xx}$ near the plateau edges may lie below the experimental detection limit. For the other fillings, we assess the uncertainty by varying the background and integration boundaries and including signal noise. The resulting thermodynamic gaps and error bars are shown in Fig. 2(g) of the main text.

# S5. Possible origins of MIM-Re spikes in the bulk data

The gate-dependent MIM bulk data [Fig. 1(b) of the main text] show narrow MIM-Re spikes accompanied by rises in MIM-Im near the incompressible plateaus. These features are most obvious near $\nu = \pm 1$ and weaker near $\nu = 0$ and 2. We focus on the prominent feature near $\nu = 1$ in Fig. S5(a) as a representative example. On the plateau, MIM-Re remains at the noise level, while MIM-Im is finite and slowly varies with $V_G$. Beyond the plateau, increasing $V_G$ produces a narrow MIM-Re spike associated with enhanced dissipation, while the concurrent rise in MIM-Im indicates reactive charging. This behavior is inconsistent with the MIM signature of a fractional QH state, which would produce an additional minimum in MIM-Im. In the following, we consider two possible origins: negative compressibility and collective motion of charged spin textures.

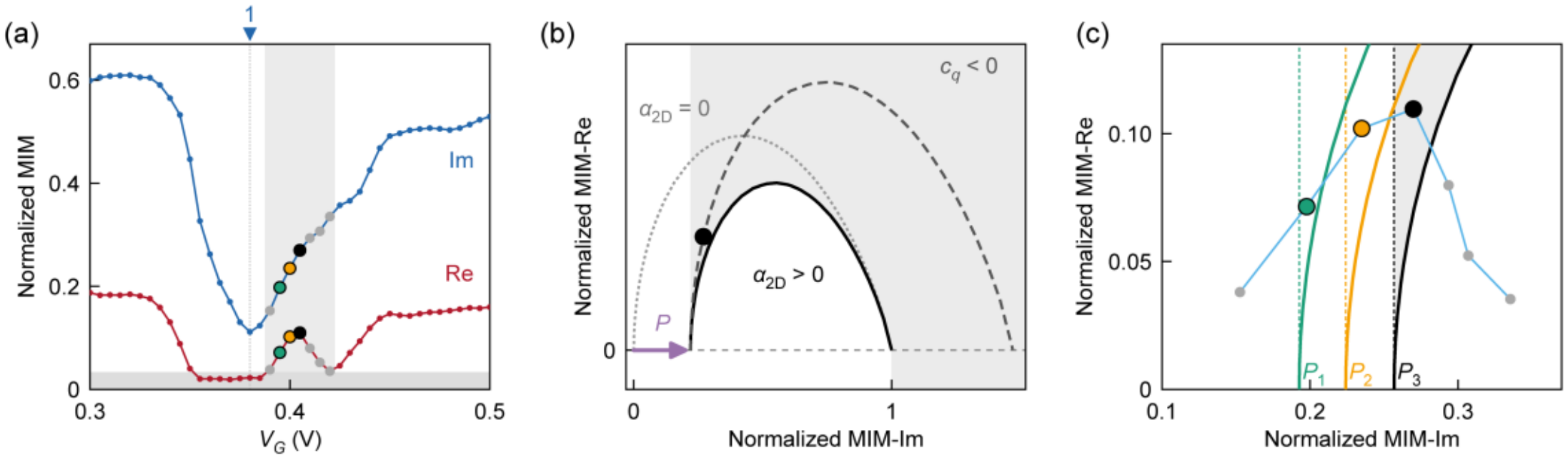

**Figure S5. Possible negative quantum capacitance near $\nu = 1$. (a)** Normalized MIM-Im and MIM-Re versus $V_G$ near $\nu = 1$, from Fig. 1(b) of the main text. Both channels use the same scale, with substrate and conducting references at MIM-Im $= 0$ and $1$. A narrow MIM-Re peak accompanies the rise of MIM-Im from its plateau minimum. The vertical gray band highlights this feature; the horizontal gray band indicates the MIM-Re noise level. The triangle and dotted line mark $\nu = 1$. **(b)** Schematic MIM-Re versus MIM-Im trajectories. Here, $\alpha_{2\mathrm{D}}$ is the sheet polarizability. The dotted and solid domes correspond to $c_q \rightarrow \infty$ without and with a polarization contribution $P$, respectively. For a fixed $P$, the dashed curve schematically shows a sweep of $\sigma_{xx}$ at a fixed negative $c_q$. The gray region outside the solid black envelope represents $c_q < 0$. **(c)** Selected points from (a), ordered by $V_G$. Green, orange, and black curves show $c_q \rightarrow \infty$ domes for $P_1 < P_2 < P_3$; vertical dashed lines mark their starting points. Each colored point lies outside its corresponding dome. Gray shading marks the region outside the $P_3$ dome.

First, the spike may be associated with negative quantum capacitance due to exchange interactions [3,4]. We extract the parameters in Fig. 2(e) of the main text using the response maps in Fig. 2(c), which assume $c_q > 0$ without a separate polarization contribution. Figure S5(b) schematically illustrates how intrinsic polarization and negative $c_q$ modify the corresponding charging trajectories. The $c_q \rightarrow \infty$ trajectory in Fig. 2(d) defines the outer envelope for $c_q > 0$. Near insulating states, polarization can contribute a finite signal $P$ to MIM-Im. This shifts the insulating endpoint from 0 to $P$ and narrows the envelope for $c_q > 0$ to the solid black dome between MIM-Im $= P$ and 1 in Fig. S5(b). For the same $P$, the dashed curve sketches a sweep of $\sigma_{xx}$ at a fixed negative $c_q$. The trajectory extends beyond the solid black envelope because the negative electronic contribution partially offsets the electrostatic charging cost, allowing a larger response than the $c_q \rightarrow \infty$ limit. The gray region outside this envelope therefore represents responses with $c_q < 0$ for that $P$.

The finite plateau signal in MIM-Im, with MIM-Re at the noise level, provides an experimental reference for $P$. MIM-Im evolves smoothly as the narrow MIM-Re peak develops. We therefore consider a smoothly varying polarization contribution, represented by three values $P_1 < P_2 < P_3$ within the MIM-Im range measured on the plateau. Figure S5(c) compares the corresponding $c_q \rightarrow \infty$ domes with selected data points from (a). For these choices of $P$, each colored experimental point lies outside its corresponding dome, indicating $c_q < 0$ within this charging model. This interpretation is qualitatively consistent with earlier thermodynamic observations of negative compressibility [3,4]. At large $|c_q|$, different negative $c_q$ values can yield nearly indistinguishable MIM responses. This reduced sensitivity, together with uncertainty in $P$, limits quantitative inversion, so we do not extract numerical values of negative $c_q$.

Second, collective motion of charged spin textures in a QH ferromagnet provides another possible explanation for the feature near $\nu = 1$. Slight doping of this state can introduce charged skyrmion textures, with evidence for their solidification reported in monolayer graphene [5]. Microwave pinning resonances consistent with a skyrmion crystal have also been observed near $\nu = 1$ in GaAs [6]. In this picture, the oscillating tip field displaces textures pinned by disorder. Reversible polarization contributes to MIM-Im, while damped motion contributes to MIM-Re. Changes in texture density, pinning, or relaxation with $V_G$ could contribute to the paired features, either alone or together with negative compressibility.

Future experiments are needed to distinguish between these two scenarios. For instance, the collective motion of charged spin textures would produce a resonant response at microwave frequencies, whereas temperature- and field-dependent measurements could test the negative compressibility scenario. As the present work focuses on the microscopic origins of the bulk and edge MIM responses, we defer a detailed study of these spikes to future work.

## S6. Microscopic quantum theory of bulk response

In this section, we calculate the density response of the QH bulk from the Landau level spectrum and wavefunctions, first without interactions and then including direct Coulomb screening within the random phase approximation (RPA). We then relate the resulting polarizability to the quantum metric and compare it with MIM measurements.

At $T = 0$, the independent particle response $\chi_0$ for normalized spinor states $a$ and $b$ with energies $\epsilon_a, \epsilon_b$ and occupations $f_a = \Theta(\mu - \epsilon_a)$ is

$$\chi_0(\mathbf{r}, \mathbf{r}'; \omega) = \sum_{a,b} \frac{f_a - f_b}{-\hbar\omega + \epsilon_a - \epsilon_b + i\eta} [\psi_a^\dagger(\mathbf{r})\psi_b(\mathbf{r})][\psi_b^\dagger(\mathbf{r}')\psi_a(\mathbf{r}')]. \tag{S6.1}$$

The state indices include spin and valley, and the density vertices are inner products of the internal spinor components. Here $\mu$ is the chemical potential, $\Theta$ is the Heaviside step function, and $\eta > 0$ is an energy broadening.

For the $\nu = 2$ bulk, we evaluate Eq. (S6.1) retaining only the $0 \rightarrow 1$ transition. The $N = 0$ Landau level is occupied and the $N = 1$ level is empty for each of the four spin and valley flavors. Each flavor has Landau level degeneracy per unit area $1/(2\pi l_B^2)$, where $l_B = \sqrt{\hbar/(e|B|)}$. The graphene Dirac spinor gives the density form factor $|F_{0\rightarrow 1}(q)|^2 = (q^2 l_B^2/4)e^{-q^2 l_B^2/2}$ [7]. The resulting density response is

$$\chi_0^{\text{bulk}}(q, \omega) \approx \frac{q^2}{2\pi} e^{-\frac{q^2 l_B^2}{2}} \left( \frac{1}{-\hbar\omega - \hbar\omega_B + i\eta} - \frac{1}{-\hbar\omega + \hbar\omega_B + i\eta} \right) \approx -\frac{q^2}{\pi\hbar\omega_B} e^{-\frac{q^2 l_B^2}{2}}, \tag{S6.2}$$

where $\hbar\omega_B = \epsilon_1 - \epsilon_0$. The final approximation applies at low frequencies in the clean limit, $\hbar\omega, \eta \ll \hbar\omega_B$. The static $q \rightarrow 0$ limit of Eq. (S6.2) gives $c_q = 0$. Since $\chi_0^{\text{bulk}}/q^2$ remains finite as $\omega \rightarrow 0$, charge conservation also gives $\sigma_{xx} = 0$.

Within RPA, direct Coulomb interactions enter through the self-consistent Hartree field, and the interacting response $\chi$ is approximated by

$$\chi_{\text{RPA}}^{\text{bulk}}(q, \omega) = \frac{\chi_0^{\text{bulk}}(q, \omega)}{1 - v(q)\chi_0^{\text{bulk}}(q, \omega)}, \qquad v(q) = \frac{e^2}{2\varepsilon q}. \tag{S6.3}$$

This Coulomb kernel describes an ungated sheet in a homogeneous dielectric background. As $q \rightarrow 0$, $v(q)\chi_0^{\text{bulk}}(q, \omega) \rightarrow 0$, so RPA leaves the leading $q^2$ coefficient unchanged. We therefore use $\chi^{\text{bulk}} \approx \chi_0^{\text{bulk}}$ for the long wavelength approximation in Eq. (4) of the main text and calculate the intrinsic polarizability below from $\chi_0^{\text{bulk}}$. The FEA includes electrostatic screening self-consistently.

The $q^2$ term in $\chi_0^{\text{bulk}}(q, 0)$ gives the $0 \rightarrow 1$ contribution $\alpha_{0\rightarrow 1}$ to the sheet polarizability $\alpha_{\text{2D}}$ of the incompressible bulk as

$$\alpha_{\text{2D}} \approx \alpha_{0\rightarrow 1} = -e^2 \lim_{q \rightarrow 0} \frac{\chi_0^{\text{bulk}}(q, 0)}{q^2} = \frac{e^2}{\pi\hbar\omega_B}. \tag{S6.4}$$

Virtual transitions between Landau levels thus give a finite polarizability even when the bulk $\sigma_{xx}$ and $c_q$ vanish. Since $\chi_0^{\mathrm{bulk}}$ is real in this limit, Eq. (S2.4) gives a purely reactive admittance, producing a finite MIM-Im signal and zero MIM-Re.

The same transition matrix elements connect the polarizability to the quantum metric. For the retained $0 \to 1$ transition, summing the two equal in-plane metric components gives the integrated trace:

$$g_{0\to 1} = \frac{4}{2\pi l_B^2}\, 2|\langle 1|x|0\rangle|^2 = \frac{1}{\pi}, \tag{S6.5}$$

where $|\langle 1|x|0\rangle|^2 = l_B^2/4$. The static polarizability along $x$ also contains a factor of two from the conjugate terms in the induced dipole, giving $\alpha_{0\to 1} = e^2 g_{0\to 1}/(\hbar\omega_B)$ [8]. The retained $0 \to 1$ transition connects dispersionless Landau levels, so $\hbar\omega_B$ is independent of momentum and can be factored out of the metric integral. Within this approximation, the measured polarizability and an independently determined gap provide an estimate of $g_{0\to 1}$ for the single $0 \to 1$ transition.

Extending the retained $0 \to 1$ calculation to all allowed virtual transitions gives $g = \sum_a g_a$ and $\alpha_{\mathrm{2D}} = e^2 \sum_a g_a / \Delta_a$ for an isotropic system, where $g_a$ is the integrated metric trace contribution of transition $a$ and $\Delta_a$ is its energy gap. The full metric obeys $g \geq |C|/(2\pi)$, where $C$ is the ground state Chern number [9]. At $|C| = 2$, the retained $g_{0\to 1}$ equals this bound numerically, while further transitions add to the full metric. For the ideal noninteracting Dirac spectrum, $\alpha_{\mathrm{2D}}/\alpha_{0\to 1} = 1 + \sum_{n=1}^{\infty} (\sqrt{n} + \sqrt{n+1})^{-3} \approx 1.247$ [10], with the retained transition contributing about 80% of the total polarizability. The polarizability therefore weights each metric contribution by the inverse of its transition energy.

We extract the sheet polarizability by matching the MIM-Im data to the self-consistent FEA of Sec. S3, using $\alpha_{\mathrm{2D}}$ as the intrinsic response to the total local field. We set $c_q = \sigma_{xx} = 0$ in graphene with $t_g = 1$ nm and vary its in-plane relative permittivity $\varepsilon_{r,\parallel}$, keeping the out-of-plane component unchanged. The corresponding sheet polarizability is calculated as $\alpha_{\mathrm{2D}}/\varepsilon_0 = (\varepsilon_{r,\parallel} - 6.9)t_g$, where 6.9 is the background in-plane relative permittivity assigned to hBN. Using the same geometry, tapping demodulation, and normalization to the metallic contrast as in Fig. 2(d) gives the calibration curve in Fig. 3(a). We invert this curve to obtain $\alpha_{\mathrm{2D}}$ from the measured MIM-Im contrast.

The theory line in Fig. 3(a) shows the dominant $0 \to 1$ contribution, $\alpha_{0\to 1}/\varepsilon_0 \approx 39.1$ nm, evaluated using the mean measured gap at $\nu = \pm 2$ in Fig. 2(g) of the main text. Using this gap to set the energy scale of the ideal Dirac spectrum, we obtain a total polarizability of $\alpha_{\mathrm{2D}}/\varepsilon_0 \approx 48.8$ nm after summing all allowed transitions. The extracted total sheet polarizabilities at $\nu = \pm 2$ are close in magnitude to the dominant contribution but lower than the full theoretical estimate. Several factors may contribute to this discrepancy. The limited sensitivity to small $c_q$ discussed in Sec. S4 may lead to an underestimated gap and hence an overestimated theoretical polarizability. Uncertainty in the tip geometry and the separation between tip and sample in the FEA can also affect the extracted values. Interaction corrections beyond Hartree screening may modify the relative transition energies and metric contributions assumed in the ideal Dirac model. Higher energies or smaller matrix elements would lower the predicted polarizability.

Equation (S6.4) also predicts the magnetic-field dependence of the polarizability. Since $\hbar\omega_B \propto B^{1/2}$ in graphene, $\alpha_{0\to 1} \propto B^{-1/2}$. Figure S6(a) shows MIM profiles across the $\nu = 2$ edge at $B$ = 3.5–8 T. We average the MIM-Im signal over the bulk at $x$ = 0.3–0.8 μm and convert it to $\alpha_{2\mathrm{D}}$ using the calibration curve in Fig. 3(a) of the main text. As shown in Fig. S6(b), $\alpha_{2\mathrm{D}}/\varepsilon_0$ increases from 34 nm at 8 T to 56 nm at 3.5 T, consistent with the $B^{-1/2}$ dependence of the $0 \to 1$ contribution.

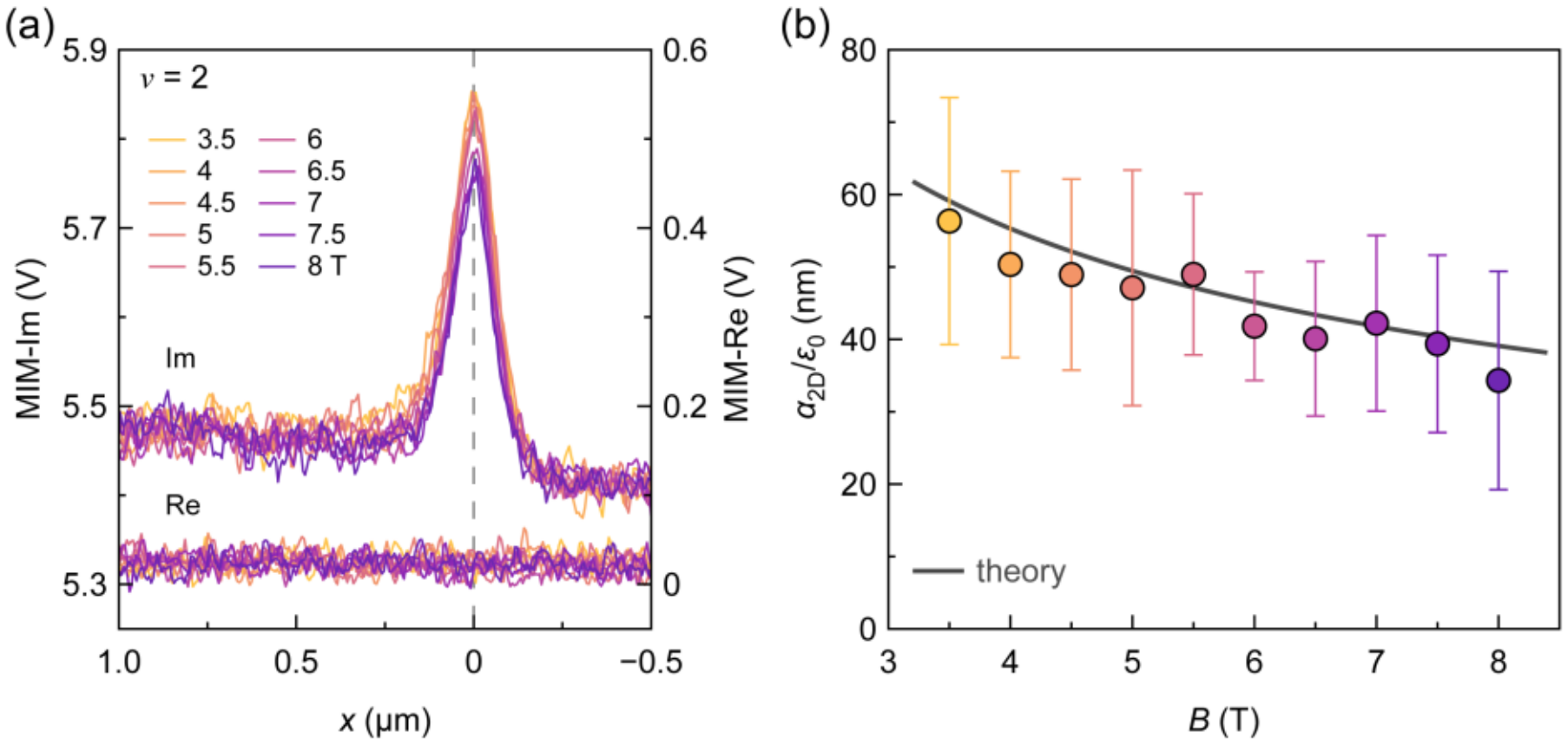

**Figure S6. Magnetic-field dependence of the $\nu = 2$ bulk polarizability. (a)** MIM-Im (left axis) and MIM-Re (right axis) profiles across the $\nu = 2$ edge at $f$ = 2.86 GHz and $B$ = 3.5–8 T, including those in Fig. 5(b) of the main text. Graphene occupies $x > 0$. **(b)** $\alpha_{2\mathrm{D}}/\varepsilon_0$ extracted from the bulk MIM-Im signal in (a), averaged over $x$ = 0.3–0.8 μm, using the calibration curve in Fig. 3(a) of the main text. Error bars reflect the noise in each MIM-Im profile over the same range. The gray line shows $e^2/(\pi\varepsilon_0\hbar\omega_B)$ from Eq. (4) of the main text, with $\hbar\omega_B \propto B^{1/2}$ normalized to the measured gap at 8 T [Fig. 2(g) of the main text].

# S7. Summary of apparent MIM edge widths in the literature

MIM has been widely used to spatially resolve topological edge channels in QH, quantum spin Hall (QSH), and quantum anomalous Hall (QAH) states. Figure S7 compares MIM edge widths reported for QH [11–13], QSH [14,15], and QAH states [16–19]. The values are taken directly from the articles or estimated from their published figures. The apparent widths span a wide range of 0.2–2 μm and substantially exceed the intrinsic width of topological edge channels, which in the QH case is set by the magnetic length ($l_B \approx 9$ nm at 8 T) [20].

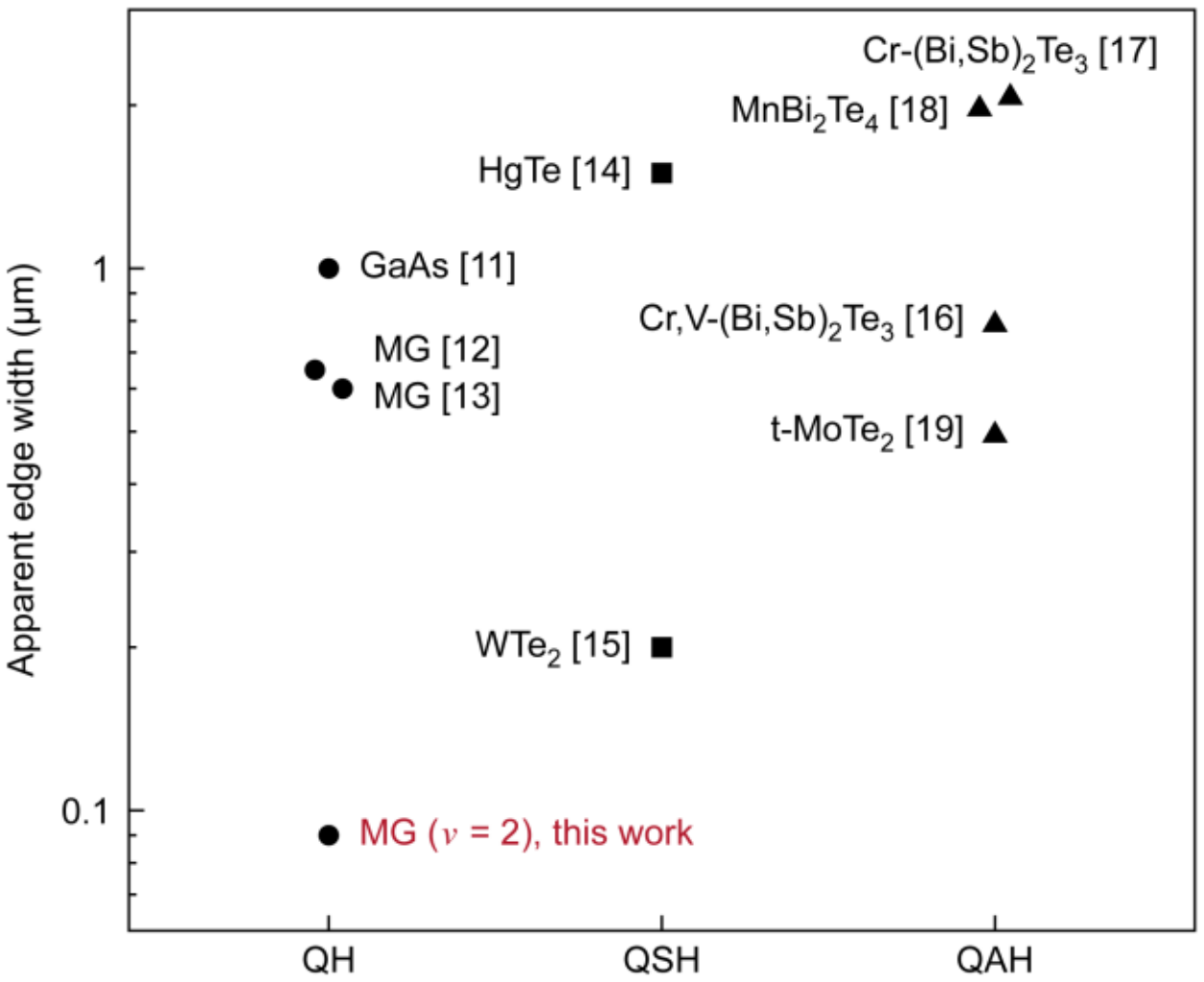

**Figure S7. Comparison of apparent MIM edge widths.** Apparent MIM edge widths for QH (circles), QSH (squares), and QAH (triangles) states, taken from reported values or estimated from published figures [11–19]. MG denotes monolayer graphene, and t-$MoTe_2$ denotes twisted bilayer $MoTe_2$. The red label identifies the $\nu = 2$ result of this work.

Both sample properties and probe geometry contribute to the apparent edge width. Edge reconstruction in a smooth confining potential, for example when the gate electrode is far away, can broaden the compressible strips [21,22]. When the bulk is not sufficiently insulating, the Hall-driven RC charging effect reported here can produce a broad feature near the edge that obscures the sharp topological edge peak. A large tip apex broadens the edge peak through the Coulomb coupling between the tip and sample. The capping layer thickness, the lift height in flying mode operation, and the tapping amplitude in tuning fork feedback also affect the apparent width. These effects must be considered when associating an MIM edge peak with a genuine dissipationless boundary mode.

The density response theory developed in Sec. S8 shows that, in samples with a hard confining potential and a fully insulating bulk, the QH edge response probed by MIM has an intrinsic transverse width set by the magnetic length, regardless of whether an edge magnetoplasmon (EMP) is excited. The measured width of the $\nu = 2$ edge peak is around 90 nm [Fig. 5(a) in the main text] and can be fully explained by broadening from the finite tip size and distance between the tip and sample, without attributing the width to EMP excitation.

## S8. Microscopic quantum theory of edge response

In this section, we describe an integer QH edge between the bulk and vacuum at filling $\nu$ within the $N = 0$ Landau level. In the equivalent channel approximation, the copropagating channels share the same transverse orbital and dispersion. We first calculate the independent particle edge response $\chi_0$, then include direct Coulomb screening within RPA.

We consider a straight edge at $x = 0$, with graphene occupying $x > 0$. The system is translationally invariant along $y$, whereas the boundary breaks translation symmetry along $x$. Let $L_y$ be the normalization length along the edge. We choose the guiding center convention $X_c = l_B^2 k_y$. The normalized projected state is $\psi_{X_c}(x, y) = L_y^{-1/2} e^{iX_c y/l_B^2} \phi(x - X_c)$. The transverse orbital is normalized by $\int dx\, |\phi(x - X_c)|^2 = 1$. The guiding centers are discrete, with spacing $2\pi l_B^2/L_y$.

The chemical potential $\mu$ sets the branch occupations through $f_X = \Theta(\mu - \epsilon_X)$, where $\epsilon_X$ is the single-particle edge energy. We use the midpoint coordinate $X$ and $X_{\pm} = X \pm l_B^2 q_y/2$ for a density transition with longitudinal wavevector $q_y$. The orbital vertex and bare guiding center kernel then reconstruct the physical density response as

$$\chi_0(x, x'; q_y, \omega) = \frac{|\nu|}{L_y} \sum_{X,X'} \Phi_X(x; q_y) (\boldsymbol{\chi}_0^{\mathrm{gc}})_{XX'}(q_y, \omega) \Phi_{X'}^*(x'; q_y), \tag{S8.1}$$

$$\Phi_X(x; q_y) = \phi^*(x - X_-)\phi(x - X_+), \qquad (\boldsymbol{\chi}_0^{\mathrm{gc}})_{XX'} = \frac{f_{X_+} - f_{X_-}}{\hbar\omega - (\epsilon_{X_-} - \epsilon_{X_+}) - i\eta} \delta_{XX'},$$

where $\delta_{XX'}$ is the Kronecker delta. The guiding center kernel describes one channel, and $|\nu|$ accounts for the equivalent channel contributions to the spatial response. The energy difference $\epsilon_{X_-} - \epsilon_{X_+}$ is positive for transitions resonant at positive drive frequency.

In the projected lowest Landau level model, the transverse orbital is a Gaussian normalized over the full line. With $\bar{x} = (x + x')/2$, its density vertices satisfy

$$\Phi_X(x; q_y)\Phi_X^*(x'; q_y) = \frac{1}{\pi l_B^2} e^{-q_y^2 l_B^2/2} \exp[-(x - x')^2/(2l_B^2)] \exp[-2(\bar{x} - X)^2/l_B^2]. \tag{S8.2}$$

The vertex product in $\chi_0$ [Eq. (S8.2)] contains three Gaussian factors. The first factor reflects the reduced orbital overlap as the guiding centers separate by $l_B^2 q_y$. The second decays rapidly once $x$ and $x'$ are separated by a few $l_B$. The third peaks at $\bar{x} = X$. In the long wavelength limit, the occupation difference selects guiding centers near the Fermi crossing, localizing the intrinsic density response over a transverse scale of order $l_B$.

Using $L_y^{-1} \sum_X \to \int dX/(2\pi l_B^2)$ and substituting Eq. (S8.2) into Eq. (S8.1) gives

$$\begin{aligned} &\chi_0(x, x'; q_y, \omega) \\ &\qquad \approx \frac{|\nu| e^{-q_y^2 l_B^2/2} e^{-(x-x')^2/(2l_B^2)}}{2\pi^2 l_B^4} \int_{\mathbb{R}} dX\, e^{-2(\bar{x}-X)^2/l_B^2} \frac{f_{X_+} - f_{X_-}}{\hbar\omega - (\epsilon_{X_-} - \epsilon_{X_+}) - i\eta}. \end{aligned} \tag{S8.3}$$

For a point tip in a uniform medium, the longitudinally transformed Coulomb kernel is

$$G(x_t, x; q_y) = \frac{1}{2\pi\varepsilon} K_0\left(|q_y|\sqrt{(x - x_t)^2 + z_t^2}\right), \tag{S8.4}$$

where $x_t$ is the lateral tip position, $z_t$ is the height of the effective point charge above graphene, $\varepsilon$ is the absolute permittivity, and $K_0$ is the modified Bessel function of the second kind. Substituting Eqs. (S8.3) and (S8.4) into Eq. (S2.3) gives the edge admittance,

$$Y_{\mathrm{ts}}(x_t, \omega) \approx -i\omega e^2 C_t^2 \int_{\mathbb{R}} \frac{dq_y}{2\pi} \int_{\mathbb{R}} dx \int_{\mathbb{R}} dx' \, G(x_t, x; q_y) \chi_0(x, x'; q_y, \omega) G(x', x_t; -q_y). \tag{S8.5}$$

The Gaussian factors in $\chi_0$ [Eq. (S8.3)] confine the intrinsic edge response to a width of order $l_B$. The Coulomb kernel and finite tip size broaden the admittance profile. As a result, $l_B$ sets the intrinsic transverse scale rather than the apparent width.

The Fermi crossing occurs at the guiding center $X_F$, where $\epsilon_{X_F} = \mu$. For a locally linear edge dispersion, the single-particle drift velocity is $v_d = (l_B^2/\hbar)(d\epsilon/dX)_{X_F}$. For resonant transitions at positive frequency, $\epsilon_{X_-} - \epsilon_{X_+} \approx -\hbar v_d q_y > 0$. Integrating in the limit $|q_y| l_B \ll 1$ gives the long wavelength density-density response of a chiral Luttinger liquid in $(1 + 1)$ dimensions [23]:

$$\chi_0^{\mathrm{edge}}(q_y, \omega) \equiv \int_{\mathbb{R}} dx \int_{\mathbb{R}} dx' \, \chi_0(x, x'; q_y, \omega) \approx -\frac{|\nu| \mathrm{sgn}(v_d) q_y}{2\pi(\hbar\omega + \hbar v_d q_y - i\eta)}. \tag{S8.6}$$

In the clean quasistatic long wavelength limit, $\chi_0^{\mathrm{edge}} \approx -|\nu|/(2\pi\hbar|v_d|)$. For fixed tip geometry, this bare model gives an off-resonant reactive admittance proportional to $|\nu|/|v_d|$.

Unlike the incompressible bulk, the gapless edge has a finite quasistatic density response, so Coulomb feedback is not suppressed in the long wavelength limit. We therefore calculate the edge density response self-consistently within RPA. For a linearized integer QH edge dominated by one charge mode, the low-energy theory is quadratic in the density fluctuations, so RPA captures the leading response within this projected long wavelength model.

The projected Coulomb interaction between guiding centers is $\mathcal{V}_{XX'}^{\mathrm{gc}}(q_y) = L_y^{-1} \int dx \, dx' \, \Phi_X^*(x; q_y) v(x, x'; q_y) \Phi_{X'}(x'; q_y)$, where $v(x, x'; q_y) = e^2 G(x, x'; q_y)$ is the Coulomb interaction kernel for two charges in the graphene plane, Fourier transformed along the edge. The RPA response of each channel is

$$\boldsymbol{\chi}_{\mathrm{RPA}}^{\mathrm{gc}}(q_y, \omega) = [\mathbf{1} - |\nu| \boldsymbol{\chi}_0^{\mathrm{gc}}(q_y, \omega) \mathcal{V}^{\mathrm{gc}}(q_y)]^{-1} \boldsymbol{\chi}_0^{\mathrm{gc}}(q_y, \omega). \tag{S8.7}$$

The factor $|\nu|$ includes the Hartree potential generated by all equivalent channels. Reconstructing the total spatial response gives

$$\chi_{\mathrm{RPA}}(x, x'; q_y, \omega) = \frac{|\nu| e^{-\frac{q_y^2 l_B^2}{2}}}{\pi l_B^2 L_y} \sum_{X,X'} \exp[-\frac{(x - X)^2}{l_B^2} - \frac{(x' - X')^2}{l_B^2}] \, (\boldsymbol{\chi}_{\mathrm{RPA}}^{\mathrm{gc}})_{XX'}(q_y, \omega). \tag{S8.8}$$

Substituting Eq. (S8.8) for $\chi_0$ in Eq. (S8.5) gives the edge admittance while retaining the transverse spatial dependence. To evaluate the magnitude of $\chi_{\mathrm{RPA}}$, we linearize the dispersion at the common Fermi crossing and approximate the vertices by $\Phi_X(x; q_y) \approx e^{-q_y^2 l_B^2/4} p_e(x)$, where $p_e(x) = |\phi(x - X_F)|^2 = \exp[-(x - X_F)^2/l_B^2]/(\sqrt{\pi} l_B)$ is normalized to unity. Integrating over $x$ and $x'$ and summing the coupled guiding centers gives the projected edge density response $\chi_{\mathrm{RPA}}^{\mathrm{edge}}(q_y, \omega)$ of a charged EMP mode. We define $\omega_{\mathrm{EMP}}(q_y)$ as the pole frequency of the RPA response in the limit $\eta \to 0$:

$$\chi_{\mathrm{RPA}}^{\mathrm{edge}}(q_y, \omega) \approx -\frac{\mathrm{sgn}(v_d)|\nu| q_y e^{-q_y^2 l_B^2/2}}{2\pi[\hbar\omega - \hbar\omega_{\mathrm{EMP}}(q_y) - i\eta]}. \tag{S8.9}$$

For $|q_y| l_B \ll 1$, the leading logarithmic dispersion is

$$\hbar\omega_{\mathrm{EMP}}(q_y) \approx -\hbar v_d q_y - \mathrm{sgn}(v_d) \frac{|\nu| e^2 q_y}{4\pi^2 \varepsilon} \ln\left[\frac{1}{|q_y| l_B}\right]. \tag{S8.10}$$

For the positive-frequency branch at $\nu > 0$, with $v_d < 0$ and $q_y > 0$, these expressions reduce to Eq. (6) and the EMP dispersion given in the main text. For an isolated uniform closed edge of perimeter $L$, the allowed momenta are $q_m = 2\pi m/L$ with nonzero integer $m$, and the positive resonance frequencies are $f_{|m|} = |\omega_{\mathrm{EMP}}(q_m)|/(2\pi)$. The pole at positive frequency selects $m$ opposite in sign to $v_d$, and $f_1$ denotes the fundamental resonance with $|m| = 1$.

For the $\nu = 2$ edge, the homogeneous dielectric model without back gate screening gives a fundamental EMP frequency of approximately 30 GHz at $|q_y| = 2\pi/L$, well above the experimental range of 0.41 to 4.91 GHz. Screening by the back gate can lower this frequency in the device. In the off-resonant limit $\omega \ll |\omega_{\mathrm{EMP}}|$, with $\eta \ll \hbar|\omega_{\mathrm{EMP}}|$, the drive frequency term in Eq. (S8.9) is only a small correction, and $\chi_{\mathrm{RPA}}^{\mathrm{edge}}$ remains nearly frequency independent. Its magnitude is governed by the collective excitation energy scale $\hbar|\omega_{\mathrm{EMP}}|$, which is much smaller than the bulk transition scale $\hbar\omega_B$, as illustrated in Fig. 5(c) of the main text. The corresponding effective capacitance $Y_{\mathrm{ts}}/(i\omega)$ is therefore nearly frequency independent [Eq. (S8.5)].

Finally, Fig. S8 shows the calculated MIM response near the EMP resonances, with the drift contribution to the EMP energy neglected and the edge chirality retained. The mode sum includes both signs of $q_m$ with $|q_m| l_B \leq 0.3$. Both channels are normalized to the MIM-Re peak of the fundamental mode. For the parameters shown, MIM-Re exhibits an absorptive peak near $f_{\mathrm{EMP}}$, while MIM-Im shows a dispersive response without crossing zero. The negligible MIM-Re signal and absence of resonant changes in the edge profiles observed in Fig. 5(a) of the main text are consistent with an off-resonant edge response at the measured frequencies. Future experiments with tunable $\omega$ and/or $\omega_{\mathrm{EMP}}$ are needed to access the resonant conditions and collective edge dynamics.

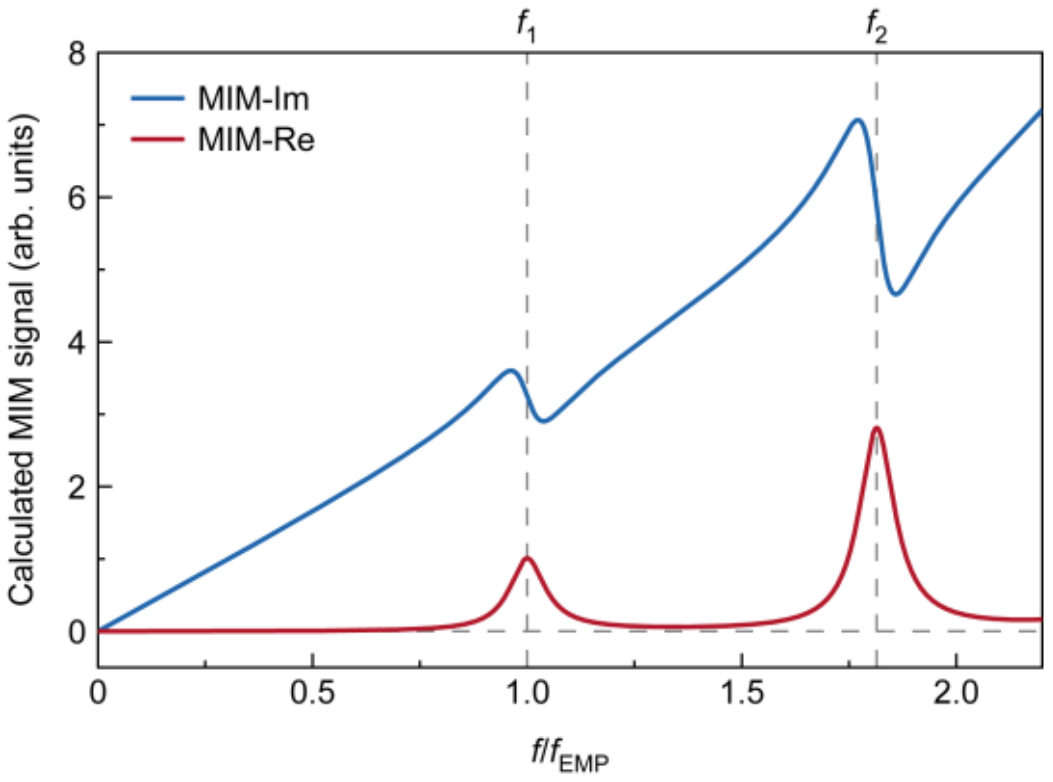

**Figure S8. Calculated MIM edge response near EMP resonances.** MIM-Im and MIM-Re for the closed $\nu = 2$ edge model without back gate screening. Dashed lines mark the fundamental resonance $f_{\mathrm{EMP}} = f_1$ and the second resonance $f_2 = 1.81 f_1$. Parameters: $L = 100$ μm, $B = 8$ T, $\varepsilon = 3.5\varepsilon_0$, effective point charge height $z_t = 70$ nm above the edge, and $\eta = hf_1/20$. The drift contribution to the EMP energy is neglected, giving $f_1 = 30$ GHz.

# S9. Finite element analysis of the MIM edge response

## S9.1. FEA implementation of the edge geometry

To calculate the edge responses in Fig. 6 of the main text, we extend the bulk FEA model of Sec. S3 to include the Hall conductivity while retaining the local quantum capacitance $c_q$. The conductivity tensor, sheet current density, and charge conservation equation are then

$$\boldsymbol{\sigma} = \begin{pmatrix} \sigma_{xx} & -\sigma_{xy} \\ \sigma_{xy} & \sigma_{xx} \end{pmatrix}; \qquad \mathbf{J} = -\boldsymbol{\sigma}\nabla_{\parallel} U; \qquad -\nabla_{\parallel} \cdot (\boldsymbol{\sigma}\nabla_{\parallel} U) + i\omega c_q (U - V) = 0. \tag{S9.1}$$

For graphene with electron doping and a magnetic field along $+z$, $\sigma_{xy} > 0$ denotes the magnitude of the Hall conductivity.

Boundary conditions are imposed separately for the electric field and charge transport. The entire tip is held at $V = 1\ \mathrm{V}$, and the return boundaries are grounded. For a straight edge, let $x > 0$ denote distance into graphene and $y$ the coordinate along the edge. At an uncontacted boundary, the normal component of the carrier current vanishes, $\hat{\mathbf{n}} \cdot \mathbf{J} = 0$, where $\hat{\mathbf{n}}$ is the outward unit normal. At $x = 0$, this condition reduces to $-\sigma_{xx}\partial_x U + \sigma_{xy}\partial_y U = 0$. The reservoir fixes $U = 0$ at the electrical contact. The Hall terms cancel in the uniform interior, whereas the boundary condition couples the normal and tangential gradients of $U$, modifying charge accumulation near the edge.

The edge calculation uses a 3D Cartesian component in COMSOL Multiphysics. Figure S9(a) shows the $x$–$z$ cross section at $y = 0$ near the edge. The tip apex geometry, hBN and graphite thicknesses, and background dielectric parameters are the same as in Sec. S3. The conical shank is 1 μm long, and the air domain extends 3 μm above the sample. To reduce the computational cost, graphene is assigned a thickness $t_g = 5$ nm, instead of the 1 nm used in Sec. S3. For a finite $\alpha_{\mathrm{2D}}$, we increase the in-plane graphene permittivity above the background value using the conversion in Sec. S6 with $t_g = 5$ nm. For both models, the gap $d$ between the tip apex and the top hBN surface is fixed at 10 nm during the lateral scan. The rectangular graphene flake occupies $0 \leq x \leq 10$ μm and $-3 \leq y \leq 3$ μm. The tip scans along $y = 0$ across the boundary at $x = 0$, while the opposite boundary at $x = 10$ μm is connected to the electrochemical reservoir.

The 3D model uses the coupled formulation described in Sec. S3, with the following PDE coefficients and current source:

$$\mathbf{c} = \frac{1}{t_g} \begin{pmatrix} \sigma_{xx} & -\sigma_{xy} & 0 \\ \sigma_{xy} & \sigma_{xx} & 0 \\ 0 & 0 & 0 \end{pmatrix}_{(x,y,z)}; \quad a = i\omega \frac{c_q}{t_g}; \quad f_{\mathrm{PDE}} = i\omega \frac{c_q}{t_g} V; \quad Q_j = i\omega \frac{c_q}{t_g} (U - V). \tag{S9.2}$$

The zero third row and column of $\mathbf{c}$ restrict carrier transport to the graphene plane. Both $f_{\mathrm{PDE}}$ and $Q_j$ have units of $\mathrm{A\,m^{-3}}$.

The uniform compressible sheet model shown in Fig. S9(b) is used at $\nu = 0.5$ to calculate the charge distributions and MIM profiles in Figs. 6(f)–6(h) of the main text. For $\nu = 2$, the model shown in Fig. S9(c) contains an incompressible bulk surrounded by a compressible edge strip of width 10 nm and gives the results in Figs. 6(b)–6(d). The parameters for both models are listed in Figs. 6(d) and 6(h) of the main text.

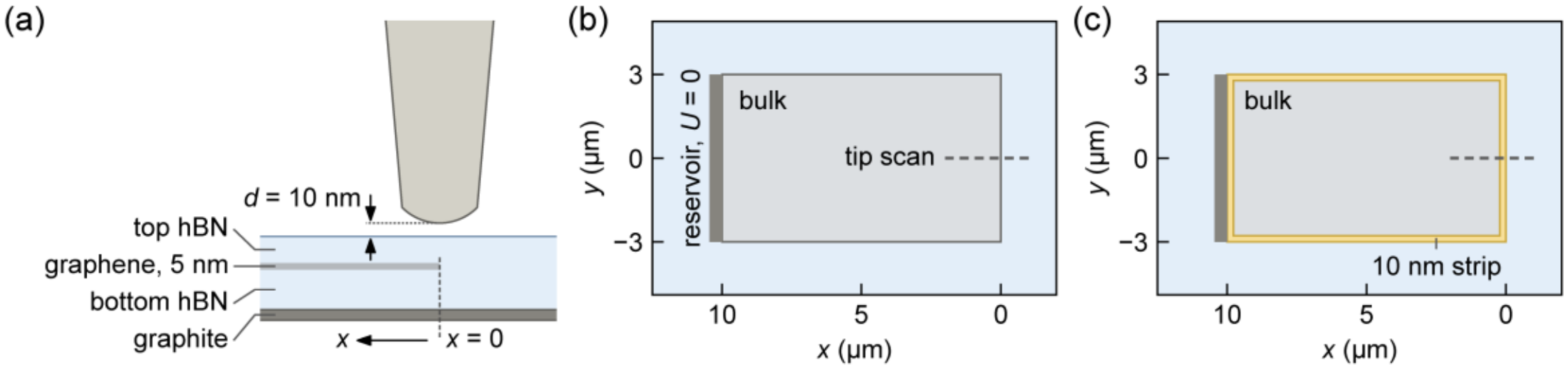

**Figure S9. Simulation geometry and models for the MIM edge response.** **(a)** Cross section of the 3D model in the $x$–$z$ plane at $y = 0$ near the graphene edge ($x = 0$); graphene occupies $x > 0$. The gap between the tip apex and the top hBN surface is $d = 10$ nm. **(b)** Top view of the uniform graphene bulk. **(c)** Same as (b) with an additional strip of width 10 nm around the perimeter, widened for clarity. The reservoir ($U = 0$) is at $x = 10$ μm, and dashed lines mark the tip scan along $y = 0$.

At each lateral tip position, the coupled equations are solved at $f = 2.86$ GHz. The real and imaginary parts of the terminal admittance $Y_{11} = I_{\mathrm{tip}}/V_t$ give the dissipative and reactive line profiles.

## S9.2. Broad MIM edge enhancement at half filling

For $\nu = 0.5$, we use the uniform compressible bulk model shown in Fig. S9(b), with $c_q$ and $\sigma_{xx}$ extracted from the bulk measurements. The calculated charge distributions and MIM profiles are shown in Figs. 6(f)–6(h) of the main text. The profiles reproduce the broad MIM-Im edge peak with a full width at half maximum (FWHM) of approximately 250 nm and the finite MIM-Re signal observed in Fig. 4(b). The boundary interrupts the circulating Hall current, leading to charge accumulation along the edge [Fig. 6(e) of the main text]. The broad peak reflects the spatial extent of this charging response, while finite longitudinal conductivity produces dissipation.

The RC charging length $\ell$ illustrated in Fig. 6(e) of the main text can be estimated from a simplified charge diffusion model. Outside the locally driven region, we neglect electrostatic feedback and take uniform $c_q$ and $\sigma_{xx}$, giving $-(\sigma_{xx}/c_q)d^2\rho_{\mathrm{2D}}/dx^2 + i\omega\rho_{\mathrm{2D}} = 0$. With $\ell = \sqrt{2\sigma_{xx}/(\omega c_q)}$, the decaying charge profile is

$$\rho_{\mathrm{2D}}(x) \propto e^{-\kappa x}, \qquad \kappa = \frac{1+i}{\ell}, \qquad |\rho_{\mathrm{2D}}(x)| \propto e^{-x/\ell}. \tag{S9.3}$$

Using $\sigma_{xx} = 0.75\ \mathrm{\mu S}$ and $c_q = 0.70\ \mathrm{\mu F\,cm^{-2}}$ at $f = 2.86$ GHz gives $\ell \approx 110$ nm. In this model, $\ell$ is the distance over which the charge amplitude falls to $1/e$ of its initial value. The MIM-Im profile tracks the change in tip admittance as the probe scans across the edge. Its FWHM also depends on the probe geometry and the full spatial charge response, so it need not equal $\ell$. The full FEA described in Sec. S9.1 yields the MIM-Im peak in Fig. 6(h) of the main text, with a FWHM of approximately 250 nm.

## S9.3. Edge response in the transition regime

The MIM-Im edge profiles in Fig. 4 of the main text evolve asymmetrically around integer filling factors $\nu = 0, 1, 2$. Slightly above these integers, the profiles develop a double-peak feature near the edge, whereas those on the lower filling side show a single broad maximum. In the following, we reproduce the asymmetric evolution of these edge features using FEA near $\nu = 2$.

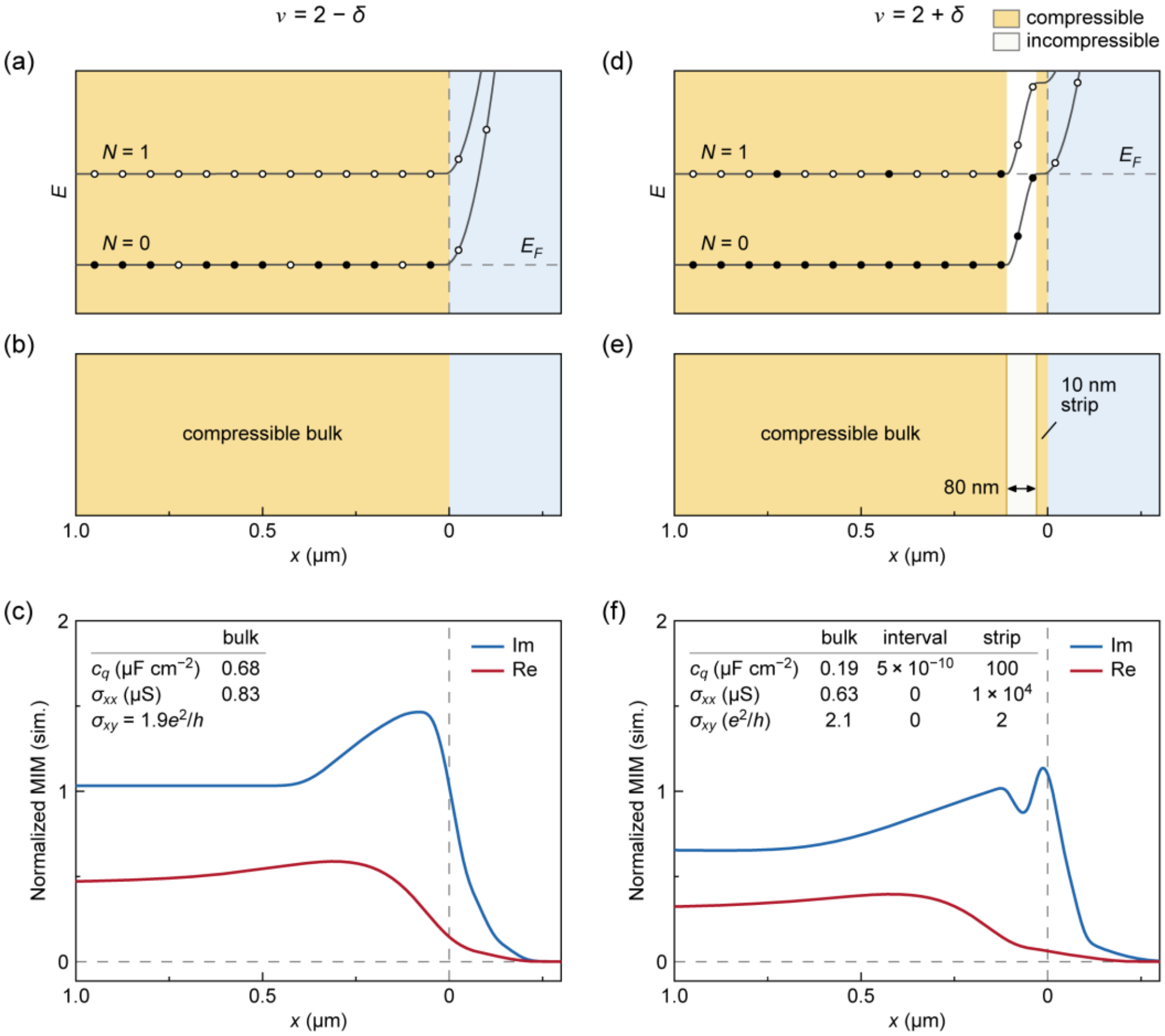

**Figure S10. Edge structure and simulated MIM profiles slightly below and above $\nu = 2$.** Here, $\delta > 0$ denotes a small filling-factor offset. **(a)** Schematic band diagram near the edge at $\nu = 2 - \delta$; the partly filled $N = 0$ level is pinned at the Fermi level $E_F$ up to the boundary. Filled and open circles denote occupied and unoccupied states. **(b)** FEA model: uniform compressible bulk, as in Fig. S9(b). **(c)** Simulated MIM-Im and MIM-Re profiles for (b). **(d)–(f)** Schematic band diagram, model configuration, and simulated profiles for $\nu = 2 + \delta$, with an 80 nm insulating interval inserted between the compressible bulk and an edge strip of width 10 nm, widened for clarity. The parameters are listed in (c) and (f). The profiles use the same background subtraction and normalization as in Fig. 6 of the main text. Dashed lines mark $E_F$, the edge at $x = 0$, and zero signal in (c) and (f). Yellow, white, and light blue denote compressible regions, the insulating interval, and the area outside the sample, respectively.

Figures S10(a) and S10(d) show schematic band diagrams near the graphene edge at $\nu = 2 - \delta$ and $\nu = 2 + \delta$, respectively. Slightly below $\nu = 2$, the chemical potential lies within the partly filled $N = 0$ Landau level, and the compressible region extends from the interior toward the boundary. We use the uniform compressible bulk model shown in Fig. S10(b) for $\nu = 2 - \delta$. The simulated profiles in Fig. S10(c) show a single broad MIM-Im peak and a finite MIM-Re response. Slightly above $\nu = 2$, additional carriers populate the $N = 1$ Landau level. The model shown in Fig. S10(e) contains a compressible bulk with finite $c_q$ and $\sigma_{xx}$ and a narrow edge strip with large values of both quantities, representing the rapidly charging limit. The intervening region, where the chemical potential lies between the two Landau levels in the schematic band diagram, is reminiscent of an incompressible strip. We model this separation phenomenologically as an insulating interval of width 80 nm. The simulated MIM-Im profile in Fig. S10(f) reproduces the double-peak feature, with one peak near the physical edge from the QH edge response and another approximately 150 nm inside the sample from bulk charging.

Near the charge neutrality point, the absence of a topological edge state at $\nu = 0$ requires a different explanation for the double-peak feature. The magnetic field dependence of the MIM data in our previous study [13] is consistent with a canted antiferromagnetic $\nu = 0$ ground state. In this state, the lowest conduction branch can bend downward near the boundary before rising toward the physical edge. If the chemical potential lies above this local minimum but below the bulk conduction band edge, it intersects the same branch on both sides of the minimum. The two spatially separated regions of low-energy charge response could contribute to the double-peak feature at $\nu = 0 + \delta$ in Fig. 4 of the main text.

# References

[1] R. Kubo, Statistical-mechanical theory of irreversible processes. I. General theory and simple applications to magnetic and conduction problems, J. Phys. Soc. Jpn. **12**, 570 (1957).

[2] T. Wang, C. Wu, M. Mogi, M. Kawamura, Y. Tokura, Z.-X. Shen, Y.-Z. You, and M. T. Allen, Probing the edge states of Chern insulators using microwave impedance microscopy, Phys. Rev. B **108**, 235432 (2023).

[3] J. P. Eisenstein, L. N. Pfeiffer, and K. W. West, Negative compressibility of interacting two-dimensional electron and quasiparticle gases, Phys. Rev. Lett. **68**, 674 (1992).

[4] F. Yang, A. A. Zibrov, R. Bai, T. Taniguchi, K. Watanabe, M. P. Zaletel, and A. F. Young, Experimental determination of the energy per particle in partially filled Landau levels, Phys. Rev. Lett. **126**, 156802 (2021).

[5] H. Zhou, H. Polshyn, T. Taniguchi, K. Watanabe, and A. F. Young, Solids of quantum Hall skyrmions in graphene, Nat. Phys. **16**, 154 (2020).

[6] H. Zhu, G. Sambandamurthy, Y. P. Chen, P. Jiang, L. W. Engel, D. C. Tsui, L. N. Pfeiffer, and K. W. West, Pinning-mode resonance of a Skyrme crystal near Landau-level filling factor $\nu = 1$, Phys. Rev. Lett. **104**, 226801 (2010).

[7] M. O. Goerbig, Electronic properties of graphene in a strong magnetic field, Rev. Mod. Phys. **83**, 1193 (2011).

[8] I. Komissarov, T. Holder, and R. Queiroz, The quantum geometric origin of capacitance in insulators, Nat. Commun. **15**, 4621 (2024).

[9] Y. Onishi and L. Fu, Topological bound on the structure factor, Phys. Rev. Lett. **133**, 206602 (2024).

[10] K. Shizuya, Electromagnetic response and effective gauge theory of graphene in a magnetic field, Phys. Rev. B **75**, 245417 (2007).

[11] K. Lai, W. Kundhikanjana, M. A. Kelly, Z.-X. Shen, J. Shabani, and M. Shayegan, Imaging of Coulomb-driven quantum Hall edge states, Phys. Rev. Lett. **107**, 176809 (2011).

[12] Y.-T. Cui *et al.*, Unconventional correlation between quantum Hall transport quantization and bulk state filling in gated graphene devices, Phys. Rev. Lett. **117**, 186601 (2016).

[13] H. Yan, C.-C. Tseng, A. Li, M. Kumar, K. Wang, S. Chu, K. Watanabe, T. Taniguchi, A. H. MacDonald, M. Yankowitz, and K. Lai, Microwave imaging of edge conductivity in graphene at charge neutrality and quantum Hall states, Phys. Rev. Lett. **136**, 176603 (2026).

[14] E. Y. Ma *et al.*, Unexpected edge conduction in mercury telluride quantum wells under broken time-reversal symmetry, Nat. Commun. **6**, 7252 (2015).

[15] Y. Shi *et al.*, Imaging quantum spin Hall edges in monolayer $WTe_2$, Sci. Adv. **5**, eaat8799 (2019).

[16] Z. Jiang, S. K. Chong, P. Zhang, P. Deng, S. Chu, S. Jahanbani, K. L. Wang, and K. Lai, Implementing microwave impedance microscopy in a dilution refrigerator, Rev. Sci. Instrum. **94**, 053701 (2023).

[17] M. Allen, Y. Cui, E. Y. Ma, M. Mogi, M. Kawamura, I. C. Fulga, D. Goldhaber-Gordon, Y. Tokura, and Z.-X. Shen, Visualization of an axion insulating state at the transition between 2 chiral quantum anomalous Hall states, Proc. Natl. Acad. Sci. U.S.A. **116**, 14511 (2019).

[18] W. Lin *et al.*, Direct visualization of edge state in even-layer $MnBi_2Te_4$ at zero magnetic field, Nat. Commun. **13**, 7714 (2022).

[19] Z. Ji, H. Park, M. E. Barber, C. Hu, K. Watanabe, T. Taniguchi, J.-H. Chu, X. Xu, and Z.-X. Shen, Local probe of bulk and edge states in a fractional Chern insulator, Nature **635**, 578 (2024).

[20] A. Coissard, A. G. Grushin, C. Repellin, L. Veyrat, K. Watanabe, T. Taniguchi, F. Gay, H. Courtois, H. Sellier, and B. Sacépé, Absence of edge reconstruction for quantum Hall edge channels in graphene devices, Sci. Adv. **9**, eadf7220 (2023).

[21] J. Yu, H. Han, K. G. Wolinski, R. Fan, A. S. Mohammadi, T. Wang, T. Wang, L. Cohen, K. Watanabe, T. Taniguchi, A. F. Young, M. P. Zaletel, and A. Yazdani, Visualizing interaction-driven restructuring of quantum Hall edge states, Nature **648**, 585 (2025).

[22] D. B. Chklovskii, B. I. Shklovskii, and L. I. Glazman, Electrostatics of edge channels, Phys. Rev. B **46**, 4026 (1992).

[23] X. G. Wen, Gapless boundary excitations in the quantum Hall states and in the chiral spin states, Phys. Rev. B **43**, 11025 (1991).